\documentclass[sigconf,natbib=true,anonymous=false,nonacm=true,balance=false]{acmart}

\usepackage{latexml}
\usepackage{amsmath,bm}
\usepackage{booktabs}
\usepackage{array}
\usepackage{float}
\usepackage{placeins}
\usepackage{needspace}
\usepackage{tikz}

\usetikzlibrary{positioning,arrows.meta}

\setcopyright{none}
\acmConference[Preprint]{Preprint}{November 2026}{}
\acmYear{2026}
\acmDOI{}
\acmISBN{}

\renewcommand\footnotetextcopyrightpermission[1]{}

\newcommand{\method}{RGCC}
\newcommand{\R}{\mathbb{R}}
\newcommand{\norm}[1]{\left\lVert#1\right\rVert_2}

\title{Asymmetric Query and Static Gallery Calibration for Frozen Composed Image Retrieval}

\iflatexml
\else
\makeatletter
\newcount\rgcc@authorindex
\pretocmd{\@typeset@author@bx}{%
  \global\advance\rgcc@authorindex by 1\relax
  \ifnum\rgcc@authorindex=2\relax
    \author@bx@wd=88pt\relax
  \else
    \author@bx@wd=130.2pt\relax
  \fi
}{}{\ClassError{acmart}{Could not set preview author-column widths}{}}
\makeatother
\fi

\iflatexml
\author{Jiaxuan Li}
\affiliation{%
  \institution{University of Electronic Science and Technology of China}
  \city{Chengdu}
  \country{China}
}
\email{lijiaxuan@std.uestc.edu.cn}

\author{Shijie Dong}
\affiliation{%
  \institution{Waseda University}
  \city{Tokyo}
  \country{Japan}
}
\email{tou@ruri.waseda.jp}

\author{Yao Liu}
\authornote{Corresponding author.}
\affiliation{%
  \institution{University of Electronic Science and Technology of China}
  \city{Chengdu}
  \country{China}
}
\email{liuyao@uestc.edu.cn}

\author{Zixiang Jin}
\affiliation{%
  \institution{Dalian University of Technology}
  \city{Dalian}
  \country{China}
}
\email{handsomejzx@163.com}

\author{Yuewei Xue}
\affiliation{%
  \institution{University of Electronic Science and Technology of China}
  \city{Chengdu}
  \country{China}
}
\email{202511081620@std.uestc.edu.cn}

\author{Weicong Li}
\affiliation{%
  \institution{University of Electronic Science and Technology of China}
  \city{Chengdu}
  \country{China}
}
\email{liweicong@std.uestc.edu.cn}

\author{Qiao Liu}
\affiliation{%
  \institution{University of Electronic Science and Technology of China}
  \city{Chengdu}
  \country{China}
}
\email{qliu@uestc.edu.cn}

\renewcommand{\shortauthors}{Jiaxuan Li et al.}

\else
\author{Jiaxuan Li}
\affiliation{%
  \institution{\begin{tabular}[t]{@{}c@{}}\strut University of Electronic Science\\\strut and Technology of China\end{tabular}}
  \city{Chengdu}
  \country{China}
}
\email{lijiaxuan@std.uestc.edu.cn}

\author{Shijie Dong}
\affiliation{%
  \institution{\begin{tabular}[t]{@{}c@{}}\strut Waseda University\end{tabular}}
  \city{Tokyo}
  \country{Japan}
}
\email{tou@ruri.waseda.jp}

\author{Yao Liu}
\authornote{Corresponding author.}
\affiliation{%
  \institution{\begin{tabular}[t]{@{}c@{}}\strut University of Electronic Science\\\strut and Technology of China\end{tabular}}
  \city{Chengdu}
  \country{China}
}
\email{liuyao@uestc.edu.cn}

\author{Zixiang Jin}
\affiliation{%
  \institution{\begin{tabular}[t]{@{}c@{}}\strut Dalian University of\\\strut Technology\end{tabular}}
  \city{Dalian}
  \country{China}
}
\email{handsomejzx@163.com}

\author{Yuewei Xue}
\affiliation{%
  \institution{\begin{tabular}[t]{@{}c@{}}\strut University of Electronic Science\\\strut and Technology of China\end{tabular}}
  \city{Chengdu}
  \country{China}
}
\email{202511081620@std.uestc.edu.cn}

\author{Weicong Li}
\affiliation{%
  \institution{\begin{tabular}[t]{@{}c@{}}\strut University of Electronic Science\\\strut and Technology of China\end{tabular}}
  \city{Chengdu}
  \country{China}
}
\email{liweicong@std.uestc.edu.cn}

\author{Qiao Liu}
\affiliation{%
  \institution{\begin{tabular}[t]{@{}c@{}}\strut University of Electronic Science\\\strut and Technology of China\end{tabular}}
  \city{Chengdu}
  \country{China}
}
\email{qliu@uestc.edu.cn}

\renewcommand{\shortauthors}{Jiaxuan Li et al.}

\fi

\begin{document}

\begin{abstract}
Post-hoc adaptation of frozen composed image retrieval (CIR) systems must accommodate asymmetric information: queries can use a reference image and modification text for each request, whereas gallery representations must remain static for pre-indexed search. We introduce Ranking-Gradient Complementary Calibration (\method), a budgeted two-stage framework for calibrating both sides while retaining a native static index. Query--difference--text calibration (QDT) first combines composed, reference-difference, and text cues to produce a low-rank query residual under a gallery score-perturbation budget. With QDT frozen, listwise derivatives across training queries are aggregated by image in its orthogonal complement and projected onto convex bounds. The resulting per-image targets are reused to fit an image-only predictor, whose single-vector corrections fold offline into $d$-dimensional gallery vectors. On a task-adapted 2.13B Qwen3-VL host, complete \method\ improves CIRR test R@1 by +1.12 points to 54.73, FashionIQ validation Mean by +1.04 to 65.31, and zero-tuning Qwen CIRR-to-CIRCO test mAP@10 by +0.53 to 43.73. It outperforms reproduced post-hoc adapters and improves 15 of 16 frozen retriever--dataset pairs, with gains up to +5.4 points on retrievers without target-CIR visual fine-tuning. QDT provides a request-conditioned query correction; static gallery calibration further refines top-rank discrimination without online candidate computation. At fixed query and Task-SVD geometry, regression yields similar measured source quality to direct listwise ranking, improves transfer on the evaluated Qwen CIRR-to-CIRCO route, and accelerates resident-feature three-rate gallery sweeps by 2.1--5.2$\times$ at half the peak VRAM. Target ablations, ANN evaluations, and latency measurements characterize mechanism and deployment boundaries. Code and evaluation scripts will be released at \url{https://github.com/Xuanzikun/RGCC}.
\end{abstract}




\maketitle

\flushbottom

\begin{figure}[!t]
\centering
\includegraphics[width=\columnwidth]{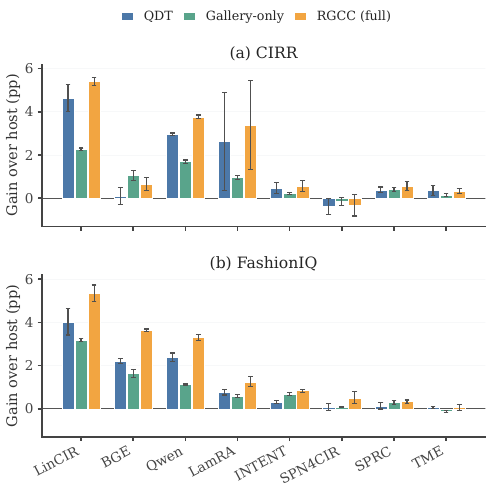}
\caption{Three-seed gains ($\pm$ SD) over eight frozen retrievers on source VAL. QDT: query-only; Gallery-only: no QDT ($P_Q=I$); \method\ (full): both stages.}
\Description{CIRR and FashionIQ panels compare query-only QDT, standalone Gallery-only without QDT, and complete two-stage RGCC gains over eight frozen hosts. Error bars show sample standard deviations across three seeds.}
\label{fig:adaptation}
\end{figure}

\section{Introduction}
Composed image retrieval (CIR) retrieves a target image matching a reference image $I_r$ modified by a text specification $T$. As strong vision-language backbones mature~\cite{bai2024sprc,jiang2024cala,sun2025cirlvlm,yang2026recall}, post-hoc embedding calibration offers a practical route to improve frozen retrievers without updating billion-parameter encoders or re-encoding image corpora. Yet real retrieval systems impose distinct information conditions on the two sides of search: at request time, a query adapter observes $(I_r,T)$ dynamically, whereas each gallery candidate must be represented by a static $d$-dimensional vector pre-computed offline for exact inner-product or approximate nearest neighbor (ANN) indexing. Existing post-hoc adapters only partially fit this setting. Query-conditioned hypernetworks such as QuARI~\cite{xing2025quari} re-project candidate vectors per query and sacrifice static indexing; querybank normalization (QB-Norm)~\cite{bogolin2022qbnorm} rescales online scores without updating stored vectors; and symmetric residual adapters such as Search-Adaptor~\cite{yoon2024searchadaptor}, though offline-foldable, apply shared modality-agnostic mappings without CIR edit cues or query--gallery subspace separation. This gap motivates our central question: \emph{given a frozen CIR retriever, how can we exploit asymmetric query and candidate information to calibrate both sides while preserving a native static gallery index?}

Calibrating both sides requires a clear division of labor. On the query side, combining the composed embedding $q$ with reference-difference ($q-r$) and standalone text ($t$) cues captures complementary edit cues, provided query shifts do not over-perturb high-variance gallery directions. On the gallery side, a predictor sees only $g_j$ and must generalize to unseen items even though one image acts as a target for some requests and a distractor for others. Crucially, a static candidate shift $\Delta_{g,j}$ is not a global popularity bias: its inner product $q_i\Delta_{g,j}^\top$ varies in sign and magnitude with each query, promoting an item along relevant edit directions while suppressing it along confusable competitor directions. Realizing this effect requires summarizing each image's role in cross-query competition into supervision learnable from $g_j$ alone.

We introduce Ranking-Gradient Complementary Calibration (\method), a budgeted two-stage framework built around this division of labor. In Stage~1, query--difference--text calibration (QDT) maps $[q;q-r;t]$ to a low-rank query shift bounded by an empirical score-perturbation RMS budget over the training gallery, and is frozen to fix competition weights. In Stage~2, we accumulate listwise derivatives across calibrated training queries in image coordinates and extract a Task-SVD basis in QDT's orthogonal complement. Confining candidate updates to this subspace cancels $\Delta_q\Delta_g^\top$ so deployed scores decompose additively, while convex feasibility projection maps heavy-tailed gradients onto bounded per-image targets. An image-only predictor regresses onto these targets and folds single-vector updates offline into $d$-dimensional indexes.

Query and gallery calibration can operate independently or together: QDT supplies a request-conditioned query shift from $(I_r,T)$, whereas static gallery calibration refines fine-grained top-rank competition among confusable candidates at zero online candidate cost---yielding consistent improvements atop an already task-adapted 2B host and substantially larger gains on frozen encoders without target-CIR visual fine-tuning. Grounded in functional-gradient learning~\cite{friedman2001gradient,burges2010lambdamart,opitz2018bier}, converting cross-query ranking derivatives into fixed per-image targets also decouples candidate predictor fitting from repeated query--candidate scoring, turning iterative listwise optimization into lightweight image-level regression whose supervision amortizes across hyperparameter sweeps once query geometry is fixed.

Our contributions consist of two technical designs and a comprehensive empirical study:
\begin{itemize}
\item \textbf{Variance-budgeted query calibration (QDT) in a two-stage CIR framework.} We calibrate an existing composed query with reference-difference and standalone text cues through a low-rank residual bounded by its score perturbation over the training gallery. Freezing QDT establishes the query geometry and calibrated competition weights for subsequent complementary gallery learning.
\item \textbf{Reusable per-image ranking-gradient supervision.} We aggregate cross-query listwise derivatives into bounded Task-SVD targets for gallery adaptation with or without QDT, replacing repeated ranking optimization with image-level regression. The resulting single-vector corrections fold offline into native $d$-dimensional indexes. With query geometry fixed, targets are reusable across predictor sweeps, reducing fitting time and memory while retaining similar measured source retrieval quality to direct ranking.
\item \textbf{Stage attribution, mechanism, and deployment verification.} Experiments across a task-adapted 2B host and eight frozen retrievers show how query-side and gallery-side calibration divide retrieval gains. Comparisons with reproduced post-hoc adapters, target controls, paired analyses, and deployment measurements characterize source and transfer behavior, identify host-dependent limits, and quantify index compatibility and online cost.
\end{itemize}

\begin{table}[!t]
\centering\scriptsize
\caption{Post-hoc adaptation for frozen CIR. Static gallery vectors are query-independent and $d$-dimensional. Candidate-side processing excludes query adaptation and vector search. Reusable targets denote fixed per-image regression supervision; ``--'' indicates no learned query/gallery mapping.}
\label{tab:positioning}
\setlength{\tabcolsep}{2pt}
\begin{tabular*}{\columnwidth}{@{\extracolsep{\fill}}lcccc@{}}
\toprule
Method & \shortstack{Gallery\\representation} & \shortstack{Query/gallery\\relation} & \shortstack{Online candidate\\processing} & \shortstack{Reusable\\image targets} \\
\midrule
QuARI-CIR~\cite{xing2025quari} & Query-specific & Query-conditioned & Projection & No \\
QB-Norm~\cite{bogolin2022qbnorm} & Static (original) & -- & Score calibration & No \\
Search-Adaptor~\cite{yoon2024searchadaptor} & Static (adapted) & Shared mapping & None & No \\
\midrule
\textbf{\method\ (ours)} & Static (adapted) & Orthogonal residuals & None & Yes \\
\bottomrule
\end{tabular*}
\end{table}

\section{Related Work}
\begin{figure*}[!t]
\centering
\includegraphics[width=0.96\textwidth]{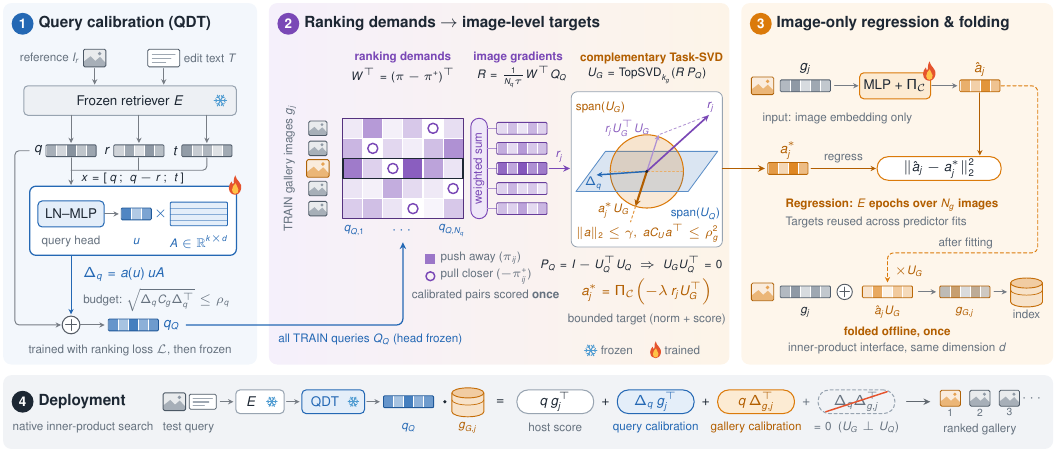}
\caption{\method\ training and single-vector deployment. Stage~1 calibrates composed queries via QDT and freezes. Stage~2 performs gallery calibration via target preparation (panel~2), aggregating cross-query listwise ranking gradients once on TRAIN into bounded complementary image targets ($k_g=64$ on CIRR, $k_g=128$ on FashionIQ), and predictor fitting (panel~3), training an image-only MLP on these reusable targets and folding updates offline into the $d$-dimensional gallery index.}
\Description{Two-stage training and deployment: Stage 1 query calibration, followed by Stage 2 gallery target preparation on source training data, image-only MLP predictor fitting, and offline gallery folding.}
\label{fig:overview}
\end{figure*}

\paragraph{Composed image retrieval.}
CIR research has advanced along multimodal composition, robust supervision, and foundation-model adaptation. Composition architectures use sentence-level prompts in SPRC~\cite{bai2024sprc}, complementary association in CaLa~\cite{jiang2024cala}, and fine-grained alignment, conflict-resolution, or debiasing modules~\cite{delmas2022artemis,wen2023tgcir,tian2025ccin,shi2025mapnet,xing2025context,fu2026airknow,li2026conesep}. Robust training handles noisy triplets via self-training in LIMN+~\cite{wen2024limn}, positive/negative scaling in SPN4CIR~\cite{liu2024spn}, noisy-correspondence learning in TME~\cite{li2025tme} and INTENT~\cite{chen2026intent}, and hard-negative mining in QuRe~\cite{kwak2025qure}. On large backbones, CIR-LVLM~\cite{sun2025cirlvlm} and ReCALL~\cite{yang2026recall} fine-tune 7B vision-language models, while zero-shot approaches use textual inversion, synthetic triplets, or chain-of-thought reasoning~\cite{saito2023pic2word,baldrati2023searle,gu2024lincir,lin2024fti4cir,li2025moa,ventura2024covr,zhang2024magiclens,tang2025osrcir,li2025ipcir,sun2025cotmr}. CLIP4Cir's Combiner~\cite{baldrati2024clip4cir} learns image--text composition, while RTD~\cite{byun2025rtd} updates the text encoder against fixed visual features. QDT refines an existing composed query under a gallery-score budget, then freezes its geometry for complementary gallery supervision.

\paragraph{Post-hoc embedding adaptation.}
General-purpose multimodal encoders~\cite{jiang2024vlm2vec,li2026qwenembedding,liu2025lamra} motivate lightweight post-hoc adapters, yet existing paradigms face distinct structural trade-offs under pre-indexed CIR (Table~\ref{tab:positioning}). QuARI~\cite{xing2025quari} contrasts static task projections with a query-conditioned candidate hypernetwork (adapted to CIR here as 27.4M QuARI-CIR), which dynamically re-projects gallery vectors per query and precludes static indexing. QB-Norm~\cite{bogolin2022qbnorm} rescales online scores via precomputed querybank statistics without updating stored vectors, while TGRC-PQ~\cite{zhou2026tgrcpq} distills teachers specifically to compensate product quantization error; our gallery targets instead derive from task ranking gradients independently of index quantization. Search-Adaptor~\cite{yoon2024searchadaptor} already adapts both query and corpus embeddings via shared residuals with recovery and prediction regularizers that fold offline; our formulation differs specifically by coupling edit-aware, score-budgeted query calibration with reusable per-image ranking-gradient targets in its orthogonal complement.

\paragraph{Functional-gradient embedding learning.}
Functional gradient boosting fits base learners to first-order loss derivatives in function space~\cite{friedman2001gradient,burges2010lambdamart}, fitting regression trees to negative embedding gradients in GB-LMNN~\cite{kedem2012nonlinear} and sequentially boosting complementary subspaces in BIER~\cite{opitz2018bier}. Rather than growing an online ensemble, we condense cross-query listwise competition under frozen calibrated queries into one bounded target per image, letting a compact image-only MLP generalize static updates to unseen items while reusing supervision across predictor sweeps.

\section{Budgeted Query and Static Gallery Calibration}
\subsection{Frozen Interface and Query Calibration (QDT)}
Given reference image $I_r$, modification text $T$, and gallery candidate $I_j$, frozen encoders output $d$-dimensional row vectors
\begin{equation}
q=E_c(I_r,T),\quad r=E_i(I_r),\quad t=E_t(T),\quad g_j=E_i(I_j)\in\R^d.
\end{equation}
Primary Qwen embeddings ($d=2{,}048$) are $\ell_2$-normalized prior to adaptation, while cross-host evaluations preserve each retriever's native scoring convention. As shown in Figure~\ref{fig:overview}, QDT first calibrates multimodal queries and is frozen; static gallery residuals are subsequently learned in QDT's orthogonal complement and folded offline into native $d$-dimensional vectors.

QDT conditions on $[q;q-r;t]$, concatenating the composed query, its difference from the reference image, and the standalone text representation. A LayerNorm--Linear--GELU--Linear network ($3d\to128\to2k$, $k=64$) outputs $z$ to produce directional weights and reference-competition gates:
\begin{equation}
u=\mathrm{normalize}(z_{1:k}),\quad v=k\,\mathrm{softmax}(z_{k+1:2k}),\quad k=64.
\end{equation}
Trainable bases $A_0,B_0\in\R^{k\times d}$ are row-normalized and scaled by $\sqrt{d/k}$ to form $A,B$, with retraction $A_0\leftarrow(A_0A_0^\top)^{-1/2}A_0$ preserving row-orthonormality; scalar gates $\alpha,\beta\in[0,0.1]$ are initialized at zero. Because isotropic Euclidean clipping would allow high-variance gallery directions to dominate score perturbations, we bound the centered score-perturbation RMS across the TRAIN gallery ($\bar g=N_g^{-1}\sum_jg_j$, $C_g=N_g^{-1}\sum_j(g_j-\bar g)^\top(g_j-\bar g)$, $\epsilon=10^{-12}$):
\begin{align}
a(w)&=\min\left\{\alpha,\frac{\rho_q}{\sqrt{\max(wAC_gA^\top w^\top,0)+\epsilon}}\right\},\label{eq:querybudget}\\
q_Q&=q+\Delta_q,\qquad\Delta_q=a(u)uA,\label{eq:qdt}
\end{align}
guaranteeing $\sqrt{\Delta_qC_g\Delta_q^\top}\leq\rho_q$ ($\rho_q=0.0415$) without renormalizing $q_Q$. Writing $r_B=rB^\top$ and $g_B=gB^\top$, QDT trains under
\begin{align}
s_{\mathrm{Q,tr}}={}&qg^\top+a(1.6u)(1.6u)Ag^\top\nonumber\\
&+\beta[2(v\odot r_B)g_B^\top-v(g_B^{\odot2})^\top].\label{eq:aux}
\end{align}
Up to a candidate-independent constant, the $\beta$ term equals $-\beta\sum_{l=1}^k v_l(r_{B,l}-g_{B,l})^2$, introducing a reference-proximity regularizer during training competition in Eq.~\eqref{eq:ranking}, while the $1.6\times$ pre-clipping gain enlarges unsaturated query updates before budget normalization cancels the factor up to $\epsilon$. At inference, we drop the $\beta$ term and use unit gain, scoring $q_Qg^\top$ with zero extra gallery storage (ablated in Section~\ref{sec:stages}).

\subsection{Ranking Gradients in Image Coordinates}
To emphasize top-rank decisions, for each TRAIN query $i$ with legal gallery $\mathcal G_i$ and positives $\mathcal P_i$, we mine the 16 highest-scoring nonpositives $\mathcal H_i$ once under $qg^\top$ (excluding $I_r$; category-masked on FashionIQ) and double their weight via $\ell_{ij}=s_{ij}/\tau+\mathbf1[j\in\mathcal H_i]\log2$ inside the listwise loss
\begin{equation}
\mathcal L=\frac1{N_q}\sum_i\left[\log\sum_{j\in\mathcal G_i}e^{\ell_{ij}}-\log\sum_{p\in\mathcal P_i}e^{\ell_{ip}}\right].\label{eq:ranking}
\end{equation}
Let $G$ stack $N_g$ gallery vectors and $Q,Q_Q$ stack $N_q$ raw and calibrated TRAIN queries ($\Delta Q=Q_Q-Q$). Freezing QDT at $s^0_{ij}=q_{Q,i}g_j^\top$ and defining $W=\pi-\pi^+$, whose rows normalize logits over $\mathcal G_i$ and $\mathcal P_i$ respectively (zero elsewhere), yields the exact gallery derivative
\begin{equation}
R=\frac{\partial\mathcal L}{\partial G}=\frac1{N_q\tau}W^\top Q_Q.\label{eq:gradient}
\end{equation}
Holding host-mined $\mathcal H_i$ fixed across both stages separates embedding calibration from competitor re-mining, while QDT-calibrated scores determine the softmax competition weights $W$. Streaming over query blocks accumulates positive attraction ($-\pi^+_{ij}$) and competitor repulsion ($\pi_{ij}$) into each row $r_j$ without materializing the $N_q\times N_g$ logit matrix, condensing an image's competing roles across queries into supervision learnable from $g_j$ alone.

\subsection{Complementary Subspace Geometry}
Updating queries and gallery items jointly alters both query geometry and the bilinear cross-term $\Delta_q\Delta_g^\top$. Freezing QDT and confining gallery residuals to its orthogonal complement eliminates this cross-term while preserving calibrated query directions. Let $U_Q\in\R^{k\times d}$ denote the reduced-QR row basis of $A$ and $P_Q=I-U_Q^\top U_Q$. \method\ extracts the top-$k_g$ right singular vectors of the projected gradient (Task-SVD):
\begin{equation}
R_\perp=RP_Q,\qquad U_G=\operatorname{TopRightSVD}_{k_g}(R_\perp).
\end{equation}
For $k_g\leq d-k$, $U_G$ maximizes $\|RU^\top\|_F^2=\sum_{l=1}^{k_g}\sigma_l^2(R_\perp)$ subject to $UU^\top=I$ and $UU_Q^\top=0$ (enforced with QR reprojection), capturing maximal remaining first-order gradient energy orthogonal to $U_Q$. For any $\Delta_g=\hat a(g)U_G$, orthogonality ($\Delta_q\Delta_g^\top=0$ and $\Delta QP_Q=0$) yields strictly additive deployed scores:
\begin{align}
q_Q(g+\Delta_g)^\top&=qg^\top+\Delta_qg^\top+q\Delta_g^\top,\label{eq:additive}\\
RP_Q&=\frac1{N_q\tau}W^\top Q_QP_Q=\frac1{N_q\tau}W^\top QP_Q.\label{eq:projectedweights}
\end{align}
Equation~\eqref{eq:projectedweights} makes the two-stage division of labor explicit: QDT shapes the calibrated competition weights $W$, whereas Task-SVD extracts the dominant residual image-space directions probed by the raw query $q$. Crucially, a static candidate shift $\Delta_{g,j}$ still produces query-varying score shifts $q_i\Delta_{g,j}^\top$ whose sign and magnitude vary with each query's direction, without query-conditioned candidate storage.

\subsection{Feasibility Projection and Target Regression}
With $Z=Q_QU_G^\top$ and uncentered second moment $C_U=Z^\top Z/N_q$, gallery coefficients are restricted to the convex feasibility set
\begin{equation}
\mathcal C=\{a:\norm a\leq\gamma,\quad aC_Ua^\top\leq\rho_g^2\}.\label{eq:gallerybudget}
\end{equation}
Here $\norm a\leq\gamma$ bounds Euclidean residual length, while $aC_Ua^\top=N_q^{-1}\sum_i(q_{Q,i}U_G^\top a^\top)^2$ bounds the uncentered mean squared score shift across TRAIN queries ($\rho_g$ caps the RMS); unlike centered $C_g$ in Eq.~\eqref{eq:querybudget}, $C_U$ remains uncentered because shifts along the mean query alter relative candidate ranks. Since $aC_Ua^\top\leq\gamma^2\lambda_{\max}(C_U)$, the score constraint is inactive when $\gamma\sqrt{\lambda_{\max}(C_U)}\leq\rho_g$ (CIRR: $0.018\leq0.0415$) and active along high-energy directions otherwise (FashionIQ: $0.072>0.0415$). Diagonalizing $C_U=V\operatorname{diag}(e)V^\top$ gives projected coordinates $x_l=(yV)_l/(1+\mu+\nu e_l)$ with nonnegative KKT multipliers $(\mu,\nu)$, solved via ball scaling or scalar bisection and differentiated through the active $1\times1$ or $2\times2$ KKT system (feasibility $<10^{-9}$, stationarity $<10^{-7}$).

Because hub candidates recur across competitor pools, raw gradient norms $\|r_jU_G^\top\|_2$ are heavy-tailed. Scaling by the median norm calibrates step size $c\gamma$ to typical gallery items while $\Pi_{\mathcal C}$ clips extreme hubs. A LayerNorm--Linear--GELU--Linear predictor ($d\to h_g\to k_g$), zero-initialized only in its output layer so fitting starts from the unmodified gallery, regresses onto bounded targets:
\begin{align}
a_j^*&=\Pi_{\mathcal C}(-\lambda r_jU_G^\top),\quad
\lambda=\frac{c\gamma}{\max(\operatorname{median}_j\norm{r_jU_G^\top},10^{-12})},\label{eq:targets}\\
\hat a_j&=\Pi_{\mathcal C}(f_\phi(g_j)),\quad\mathcal L_{\mathrm{fit}}=\frac1{N_gk_g}\sum_j\norm{\hat a_j-a_j^*}^2.\label{eq:fit}
\end{align}
On CIRR, where the score bound is inactive and 99.98\%--99.99\% of targets saturate the norm sphere, Eq.~\eqref{eq:targets} simplifies for saturated targets to $a_j^*=-\gamma h_j/\|h_j\|_2$ ($h_j=r_jU_G^\top$), supervising bounded ranking-descent directions; on FashionIQ, the active score ellipsoid adjusts both direction and magnitude. Gallery-only ($q$), which has no learned query subspace, sets $P_Q=I$ (Task-full), whereas two-input QD ($[q;q-r]$) recomputes $P_Q$ from its frozen basis.

\paragraph{Constrained first-order alignment.}
Completing the square shows that $a_j^*=\Pi_{\mathcal C}(-\lambda h_j)$ solves the local proximal subproblem $\arg\min_{a\in\mathcal C}\{\langle h_j,a\rangle+\norm{a}^2/(2\lambda)\}$, ensuring $\langle h_j,a_j^*\rangle\leq -\|a_j^*\|_2^2/\lambda\leq 0$ on TRAIN. Stacking targets and predictions as $A^*,\widehat A$ with $H=RU_G^\top$ yields
\begin{equation}
\langle H,\widehat A\rangle_F\leq\langle H,A^*\rangle_F+\|H\|_F\|\widehat A-A^*\|_F.\label{eq:fiterror}
\end{equation}
Although Eq.~\eqref{eq:fiterror} certifies a first-order descent direction on TRAIN at the starting gallery only when its right-hand side is negative and is not an out-of-sample generalization bound, it separates reconstruction error from directional alignment: high Frobenius residuals can coexist with negative inner-product alignment $\langle H,\widehat A\rangle_F$, which we evaluate alongside held-out retrieval in Section~\ref{sec:designanalysis}.

\subsection{Offline Folding and Multi-Vector Extension}
Single-vector hosts fold $g_{G,j}=g_j+\hat a_jU_G\in\R^d$ offline and score via $q_Qg_{G,j}^\top$, preserving exact dimensionality and zero online candidate compute as ANN structures rebuild offline over $g_G$. With $I=\sum_i|\mathcal G_i|$ query--candidate interactions, $E$ epochs, per-image predictor cost $C_f$, and matched updates $B_u=\lceil N_g/512\rceil$ per epoch, evaluating $K$ predictor configurations at fixed QDT and Task-SVD geometry costs
\begin{align}
T_{\mathrm{direct}}(K)&=C_{\mathrm{prep,D}}+K\big[\Theta(EI)+\Theta(EB_uN_gC_f)\big],\label{eq:scalingdirect}\\
T_{\mathrm{reg}}(K)&=C_{\mathrm{prep,R}}+K\Theta(EN_gC_f),\label{eq:scaling}
\end{align}
where $C_{\mathrm{prep,R}}=\Theta(I)+C_{\mathrm{basis}}$ computes gradients and singular vectors once, amortizing preparation across learning-rate or architecture sweeps.

For $M$-token max-similarity hosts ($M=32$, $d=256$), training applies Eq.~\eqref{eq:aux} per token before maximization and deployment scores $s^0_{ij}=\max_m q_{Q,i}g_{jm}^\top$, using normalized token means for reference and predictor inputs. With global TRAIN token mean $\bar g_{\mathrm{tok}}$ and covariance $C_{\mathrm{tok}}=N_g^{-1}\sum_{j,m}(g_{jm}-\bar g_{\mathrm{tok}})^\top(g_{jm}-\bar g_{\mathrm{tok}})$, bounding $\sum_m x_{jm}^2\geq\max_m x_{jm}^2$ for $x_{jm}=\Delta_q(g_{jm}-\bar g_{\mathrm{tok}})^\top$ provides a conservative variance budget. Adding a shared image shift $\delta_j=\hat a_jU_G$ to every token preserves the maximizing token at fixed $q_Q$:
\begin{equation}
\max_m q_Q(g_{jm}+\delta_j)^\top=\max_m q_Qg_{jm}^\top+q_Q\delta_j^\top,\label{eq:multivec}
\end{equation}
giving exact image-level derivatives $r_j=(N_q\tau)^{-1}\sum_i(\pi_{ij}-\pi^+_{ij})q_{Q,i}$ at $\delta_j=0$ while scoring $(q_QU_G^\top)\hat a_j^\top$ additively alongside native tokens (or equivalently folding $\delta_j$ into unnormalized tokens; Section~\ref{sec:deployment}).

\begin{table*}[t]
\centering\footnotesize
\caption{Benchmark comparison on CIRR TEST and FashionIQ VAL (\%). $\dagger$: extra training data. Bold marks the best result within each block.}
\label{tab:main}
\setlength{\tabcolsep}{2.5pt}
\begin{tabular*}{\textwidth}{@{\extracolsep{\fill}}lllrrrrrrr@{}}
\toprule
&&&\multicolumn{4}{c}{CIRR test}&\multicolumn{3}{c}{FashionIQ validation}\\
\cmidrule(lr){4-7}\cmidrule(lr){8-10}
Method&Venue / Year&Backbone&R@1&R@5&$R_s$@1&Avg.&R@10&R@50&Mean\\\midrule
ARTEMIS~\cite{delmas2022artemis}&ICLR 2022&ResNet-152 / BiGRU&16.96&46.10&39.99&43.05&26.05&50.29&38.17\\
TG-CIR~\cite{wen2023tgcir}&MM 2023&CLIP ViT-B/16&45.25&78.29&72.84&75.57&51.32&73.09&62.21\\
SPRC~\cite{bai2024sprc}&ICLR 2024&BLIP-2&51.96&82.12&80.65&81.39&54.72&74.97&64.85\\
CaLa~\cite{jiang2024cala}&SIGIR 2024&BLIP-2&49.11&81.21&76.27&78.74&46.69&69.22&57.96\\
LIMN+$^{\dagger}$~\cite{wen2024limn}&TPAMI 2024&CLIP ViT-L/14&43.33&75.41&69.28&72.35&\textbf{57.43}&\textbf{78.60}&\textbf{68.01}\\
CoVR-2$^{\dagger}$~\cite{ventura2024covr}&TPAMI 2024&BLIP-2&50.43&81.08&76.75&78.92&49.97&71.17&60.57\\
BLIP4CIR + SPN$^{\dagger}$~\cite{liu2024spn}&MM 2024&BLIP-base&46.43&77.64&75.74&76.69&46.98&69.63&58.30\\
SPRC + SPN$^{\dagger}$~\cite{liu2024spn}&MM 2024&BLIP-2&55.06&83.83&81.54&82.69&56.37&76.45&66.41\\
CIR-LVLM~\cite{sun2025cirlvlm}&AAAI 2025&Qwen-VL-Chat (7B)&53.64&83.76&79.12&81.44&56.21&76.14&66.17\\
CCIN~\cite{tian2025ccin}&CVPR 2025&CLIP&53.41&84.05&--&--&54.41&74.76&64.59\\
TME~\cite{li2025tme}&CVPR 2025&BLIP-2&53.42&82.99&81.04&82.02&55.16&75.02&65.09\\
QuRe~\cite{kwak2025qure}&ICML 2025&BLIP-2&52.22&82.53&78.51&80.52&52.60&73.48&63.04\\
MAPNet~\cite{shi2025mapnet}&ICCV 2025&BLIP-2&54.65&\textbf{84.93}&81.15&83.04&55.70&76.20&65.95\\
ConText-CIR$^{\dagger}$~\cite{xing2025context}&CVPR 2025&OpenCLIP ViT-H&55.24&84.85&\textbf{82.96}&\textbf{83.91}&--&--&--\\
ReCALL~\cite{yang2026recall}&CVPR 2026&Qwen2.5-VL-7B&\textbf{55.52}&84.07&81.49&82.78&57.04&76.42&66.73\\
Air-Know~\cite{fu2026airknow}&CVPR 2026&BLIP-2&51.97&82.25&79.21&80.73&55.75&75.72&65.74\\
ConeSep~\cite{li2026conesep}&CVPR 2026&BLIP-2&53.06&83.45&81.23&82.34&55.58&75.88&65.73\\
INTENT~\cite{chen2026intent}&AAAI 2026&BLIP-2&53.37&83.16&80.24&81.70&55.31&75.16&65.24\\
\midrule
\multicolumn{10}{l}{\textit{Post-hoc adaptation of frozen task-adapted host (2.13B parameters, standard training splits only)}}\\
Backbone&--&Qwen3-VL-Emb-2B&53.61&83.52&77.90&80.71&53.86&74.67&64.27\\
QDT only&--&Qwen3-VL-Emb-2B&54.39&\textbf{84.09}&\textbf{80.10}&\textbf{82.09}&54.38&75.51&64.95\\
\method\ (ours)&--&Qwen3-VL-Emb-2B&\textbf{54.73}&84.02&80.07&82.05&\textbf{54.93}&\textbf{75.69}&\textbf{65.31}\\
\bottomrule
\end{tabular*}
\par\smallskip\begin{minipage}{\textwidth}\scriptsize Published results follow original protocols. Extra data ($\dagger$): LIMN+ self-training/corrected captions; CoVR-2 video triplets; SPN generated triplets; ConText-CIR aggregated CIR sources. Avg.$=(R@5+R_s@1)/2$; FashionIQ Mean averages category-macro R@10 and R@50; INTENT uses 0\% noise. Full Host $\to$ \method\ cutoffs: CIRR test R@10 $91.06\to 91.50$, R@50 $98.29\to 98.32$, $R_s$@2 $91.30\to 92.59$, $R_s$@3 $97.01\to 97.39$; FashionIQ R@10/R@50 on Dress $47.99/72.09\to 49.68/73.49$, Shirt $56.33/75.07\to 56.66/75.45$, Toptee $57.27/76.85\to 58.46/78.12$.\end{minipage}
\end{table*}

\section{Experimental Setup}
\paragraph{Datasets and evaluation protocol.}
We evaluate on official CIRR~\cite{liu2021cirr} (28,225 TRAIN queries, 16,939 TRAIN images, and 4,181 VAL queries; reference excluded), FashionIQ~\cite{wu2019fashioniq} (18,000 TRAIN queries, 46,609 TRAIN images, and 6,016 VAL queries across Dress, Shirt, and Toptee), and zero-tuning CIRR-to-CIRCO transfer (123,403-image gallery). Checkpoints are selected on source VAL by CIRR R@1 and FashionIQ Mean: source VAL supports ablation and efficiency analyses, official CIRR and CIRCO TEST servers evaluate primary and matched-objective models, and CIRCO VAL serves strictly as a zero-tuning transfer diagnostic. As SHA-256 hashing finds 25/2,297 CIRR and 1,322/15,536 FashionIQ VAL images with exact TRAIN byte matches, we also audit byte-disjoint subsets (perceptual near-duplicates may remain). All moments, hard negatives, gradients, subspaces, and targets use source TRAIN only.

\paragraph{Primary host and adapter implementation.}
Primary hosts adapt Qwen3-VL-Embedding-2B~\cite{li2026qwenembedding} once per source dataset (host seeds 20261109 on CIRR and 20261112 on FashionIQ, trained independently of adapters) via LoRA ($r=16,\alpha=32$, zero dropout, no bias, 17.4M parameters) on language-layer \texttt{q/k/v/o/gate/up/down} projections with a frozen vision tower, max 1,843,200 pixels and 8,192 tokens, BF16 autocast with FP32 loss, AdamW ($2\times10^{-5}$, batch 512, $\tau=0.07$, epoch 4 on CIRR and 10 on FashionIQ), official task prompts, and lowercased concatenated FashionIQ captions, remaining strictly frozen thereafter. QDT trains for 10 epochs ($k=64$, width 128, batch 512, network/scalar learning rates $2\times10^{-4}$ and $0.01$, $\tau=0.07$). Gallery predictors train for 20 epochs (batch 512, AdamW, weight decay $0.01$, gradient clip $1$) with $(k_g,h_g)=(64,128)$, $\gamma=0.1$, $c=10$, $\tau=0.07$, rate $2\times10^{-4}$ on CIRR, and $(k_g,h_g)=(128,96)$, $\gamma=0.3$, $c=1$, $\tau=0.035$, rate $1.25\times10^{-4}$ on FashionIQ (screened over $c\in\{0.1,1,10\},\gamma\in\{0.01,0.03,0.1\}$, with staged local refinement on source VAL), using shared budgets $\rho_q=\rho_g=0.0415$.

\paragraph{Numerical protocol.}
Gallery predictors, optimizer states, regression losses, and direct-ranking logits, softmaxes, and coefficient gradients execute in FP32 with AMP and TF32 disabled. Shared gradient aggregation, subspace SVD, feasibility projection, and static exact evaluation use FP64; frozen QDT retains FP32 parameters trained with FP64 scores, while multi-vector and query-conditioned baselines preserve their native scorers.

\paragraph{Cross-retriever hosts and post-hoc baselines.}
Cross-host experiments span eight frozen retrievers in native dimensions: Qwen (2,048), LinCIR (768, pseudo-token query encoder), BGE (768, normalized image+text addition), SPN4CIR (256), 32-token SPRC, TME, and INTENT ($32\times 256$ native token-max scoring), and 7B LamRA-Ret (3,584; official CIRCO prompt and pixel cap). Cross-host Gallery-only uses the same recipe and raw queries ($P_Q=I$), rebuilding TRAIN gradients, Task-full bases, and constraint covariance. On the primary host, external post-hoc adapters share identical cached embeddings and select one configuration per dataset by three-seed VAL mean: 27.41M QuARI-CIR (our CIR adaptation of QuARI~\cite{xing2025quari}; width 640, rank 64, 8 heads, 4 layers/steps, 10 epochs, batch 512, rates $\{10^{-5},5\times10^{-5},2\times10^{-4}\}$, noise $\{0,1\}$, batch targets plus two top-100 feature neighbors); 4.20M Search-Adaptor~\cite{yoon2024searchadaptor} (shared $2048\to 512\to 2048$ ReLU residual and predictor MLPs, batch 128, 10 negatives, up to 2,000 updates over rates $\{10^{-3},10^{-4},10^{-5}\}$ crossed with recovery $\{0,0.1,1\}$ and prediction $\{0,0.01,0.1\}$ L1 penalties); and Dynamic IS QB-Norm~\cite{bogolin2022qbnorm} ($(\beta,k)\in\{1,5,10,20,50\}\times\{1,5,10\}$ over the full TRAIN querybank). Matched-capacity controls---direct ranking and second query residual heads---share \method's architecture and bounds over $\{2\times10^{-5},2\times10^{-4},2\times10^{-3}\}$ on CIRR and $\{2\times10^{-5},1.25\times10^{-4},2\times10^{-3}\}$ on FashionIQ (multipliers $\{0.1,1,10\}$ for joint optimization; in Table~\ref{tab:factorial}, random-basis runs select one rate per basis by three-seed source-VAL mean and average five bases per seed on CIRR and one on FashionIQ). In Table~\ref{tab:efficientdirect}, direct ranking runs $B_u=\lceil N_g/512\rceil$ steps/epoch (34/92), caches base scores $Q_QG^\top$, and refreshes $\hat a$ each step over the full gallery or the batch union of positives, 16 fixed hard negatives/query, and 256/2,048 random negatives/category.

\paragraph{Timing and statistical protocols.}
Wall-clock measurements on an isolated RTX 4090 separate resident-feature gallery fitting (Table~\ref{tab:efficientdirect}), disk-to-checkpoint workflows (Section~\ref{sec:deployment}), and encoder-inclusive online queries (Table~\ref{tab:encoderlatency}). Learned adapters report three-seed means over 20261110/11/12 (including Table~\ref{tab:main} TEST means from per-seed VAL-selected checkpoints; SDs in Tables~\ref{tab:externaladapter}--\ref{tab:encoderlatency}), while deterministic baselines give single scores. Paired 95\% CIs use 10,000 reference-group bootstrap resamples (category-stratified on FashionIQ) given trained heads; cross-host gallery CIs jointly resample paired seeds and reference groups as unadjusted pointwise summaries.

\section{Experiments}
We organize our evaluation around five sequential questions:
(1)~Is complete two-stage calibration effective across task-adapted hosts, reproduced post-hoc adapters, and diverse frozen backbones (Section~\ref{sec:rq1})?
(2)~How do query calibration and static gallery adaptation divide the overall gain (Section~\ref{sec:stages})?
(3)~Why do static ranking-gradient targets generalize to held-out retrieval (Section~\ref{sec:designanalysis})?
(4)~How much repeated fitting cost does target reuse save at matched retrieval quality (Section~\ref{sec:efficiency})?
(5)~How does offline folding deploy under ANN indexing and serving-latency constraints (Section~\ref{sec:deployment})?

\begin{table}[!t]
\centering\footnotesize
\caption{Zero-tuning transfer from CIRR to CIRCO TEST. Published methods retain their original training protocols.}
\label{tab:maincirco}
\setlength{\tabcolsep}{2.5pt}
\begin{tabular*}{\columnwidth}{@{\extracolsep{\fill}}llrrrr@{}}\toprule
&&\multicolumn{4}{c}{mAP@K}\\
\cmidrule(lr){3-6}
Method&Venue / Year&5&10&25&50\\\midrule
\multicolumn{6}{@{}l}{\textit{Published systems: original source protocols}}\\
Pic2Word~\cite{saito2023pic2word}&CVPR 2023&8.72&9.51&10.64&11.29\\
SEARLE-XL~\cite{baldrati2023searle}&ICCV 2023&11.68&12.73&14.33&15.12\\
LinCIR~\cite{gu2024lincir}&CVPR 2024&19.71&21.01&23.13&24.18\\
MagicLens-L~\cite{zhang2024magiclens}&ICML 2024&34.10&\textbf{35.40}&\textbf{38.10}&\textbf{39.20}\\
CoVR-2~\cite{ventura2024covr}&TPAMI 2024&28.29&29.55&32.18&33.26\\
ConText-CIR~\cite{xing2025context}&CVPR 2025&31.74&32.64&35.05&36.42\\
OSrCIR~\cite{tang2025osrcir}&CVPR 2025&30.47&31.14&35.03&36.59\\
LDRE + IP-CIR~\cite{li2025ipcir}&CVPR 2025&32.75&34.26&36.86&38.03\\
CoTMR~\cite{sun2025cotmr}&ICCV 2025&32.23&32.72&35.60&36.83\\
LamRA-Ret~\cite{liu2025lamra}&CVPR 2025&33.20&--&--&--\\
LamRA-Ret + Rank~\cite{liu2025lamra}&CVPR 2025&\textbf{42.80}&--&--&--\\
\midrule
\multicolumn{6}{@{}l}{\textit{Zero-tuning}}\\
Backbone&--&42.75&43.20&45.91&46.98\\
QDT only&--&$42.83$&$43.54$&$46.17$&$47.30$\\
\method\ (ours)&--&$\mathbf{43.01}$&$\mathbf{43.73}$&$\mathbf{46.34}$&$\mathbf{47.47}$\\
\bottomrule\end{tabular*}
\end{table}

\begin{table}[!t]
\centering\footnotesize
\caption{Post-hoc adapters and stage configurations on source VAL.}
\label{tab:externaladapter}
\setlength{\tabcolsep}{2.8pt}
\begin{tabular*}{\columnwidth}{@{\extracolsep{\fill}}lrrr@{}}
\toprule
Adapter & CIRR R@1 & FIQ Mean & Trainable params (M)\\
\midrule
Backbone &54.96&64.27&0\\
QDT only &$56.28\pm0.11$&$64.95\pm0.28$&1.08\\
\midrule
QuARI-CIR~\cite{xing2025quari} &$55.01\pm0.25$&$64.33\pm0.10$&27.41\\
Search-Adaptor~\cite{yoon2024searchadaptor}&$55.07\pm0.14$&$64.44\pm0.03$&4.20\\
QB-Norm~\cite{bogolin2022qbnorm}&55.15&64.53&0\\
QDT + QB-Norm &$56.51\pm0.29$&$64.86\pm0.13$&1.08\\
\method\ + QB-Norm &$56.56\pm0.07$&$64.98\pm0.07$&1.35/1.29\\
\midrule
QDT + query residual&$56.38\pm0.14$&$65.05\pm0.20$&1.35/1.29\\
\method\ (ours) &$\mathbf{56.65\pm0.11}$&$\mathbf{65.31\pm0.20}$&1.35/1.29\\
\bottomrule
\end{tabular*}
\par\smallskip\begin{minipage}{\columnwidth}\scriptsize Trainable parameters exclude the frozen host; paired counts denote CIRR/FashionIQ.\end{minipage}
\end{table}

\begin{table*}[t]
\centering\scriptsize
\caption{Adaptation across eight frozen retrievers on source VAL. Bold marks the highest mean per host.}
\label{tab:plugins}
\setlength{\tabcolsep}{2pt}
\begin{tabular*}{\textwidth}{@{\extracolsep{\fill}}llrrrrrrrrr@{}}\toprule
&&\multicolumn{5}{c}{CIRR R@1}&\multicolumn{4}{c}{FashionIQ Mean}\\
\cmidrule(lr){3-7}\cmidrule(lr){8-11}
Host&Encoder&Base&QDT&G-only&\method&RGCC-LR&Base&QDT&G-only&\method\\\midrule
SPN4CIR~\cite{liu2024spn}&BLIP-base&\textbf{48.05}&$47.66\pm0.37$&$47.90\pm0.17$&$47.73\pm0.51$&$47.99\pm0.35$&57.87&$57.96\pm0.15$&$57.96\pm0.01$&$\mathbf{58.38\pm0.28}$\\
LinCIR~\cite{gu2024lincir}&CLIP ViT-L/14&25.14&$29.77\pm0.62$&$27.40\pm0.06$&$30.53\pm0.18$&$\mathbf{30.59\pm0.15}$&36.52&$40.55\pm0.61$&$39.69\pm0.07$&$\mathbf{41.88\pm0.38}$\\
SPRC~\cite{bai2024sprc}&ViT-L + Q-Former&51.93&$52.32\pm0.13$&$52.33\pm0.11$&$52.49\pm0.22$&$\mathbf{52.53\pm0.19}$&61.71&$61.85\pm0.15$&$61.99\pm0.10$&$\mathbf{62.04\pm0.08}$\\
TME~\cite{li2025tme}&EVA-G + Q-Former&54.96&$55.33\pm0.23$&$55.12\pm0.07$&$55.31\pm0.11$&$\mathbf{55.48\pm0.12}$&64.55&$\mathbf{64.62\pm0.06}$&$64.44\pm0.04$&$64.61\pm0.15$\\
INTENT$^{*}$~\cite{chen2026intent}&EVA-G + Q-Former&55.54&$56.01\pm0.27$&$55.76\pm0.04$&$\mathbf{56.10\pm0.26}$&$\mathbf{56.10\pm0.26}$&64.79&$65.11\pm0.06$&$65.48\pm0.08$&$\mathbf{65.63\pm0.07}$\\
LamRA-Ret~\cite{liu2025lamra}&Qwen2-VL-7B&47.69&$50.31\pm2.28$&$48.66\pm0.10$&$\mathbf{51.07\pm2.06}$&$\mathbf{51.07\pm2.06}$&63.25&$64.02\pm0.13$&$63.84\pm0.06$&$\mathbf{64.50\pm0.23}$\\
Original Qwen&Qwen3-VL-Emb&48.27&$51.22\pm0.06$&$49.96\pm0.07$&$\mathbf{52.04\pm0.08}$&$\mathbf{52.04\pm0.08}$&55.65&$58.04\pm0.20$&$56.80\pm0.04$&$\mathbf{58.97\pm0.13}$\\
Original BGE&BGE-VL&42.76&$42.87\pm0.38$&$\mathbf{43.81\pm0.24}$&$43.42\pm0.31$&$43.42\pm0.31$&44.82&$47.04\pm0.10$&$46.46\pm0.20$&$\mathbf{48.45\pm0.06}$\\
\bottomrule\end{tabular*}
\par\smallskip\begin{minipage}{\textwidth}\scriptsize G-only: Gallery-only without QDT ($P_Q=I$). Shared-split evaluations of released weights (distinct from Table~\ref{tab:main}; SDs are descriptive, not significance tests; on FIQ, RGCC-LR selects the fixed source rate on all eight hosts, equaling \method). LinCIR adaptation is supervised; INTENT/TME use 0.2/0.0-noise weights ($^*$INTENT keeps its native reference policy); SPRC, TME, and INTENT preserve native 32-token max scoring via Eq.~\eqref{eq:multivec}.\end{minipage}
\end{table*}

\subsection{Effectiveness Across Hosts and Adapters}\label{sec:rq1}
\paragraph{Benchmark and zero-tuning transfer results.}
Even after target-task LoRA adaptation of the 2.13B Qwen host, post-hoc bilateral calibration extracts consistent further gains across all 11 headline metrics on source and zero-tuning transfer benchmarks (Tables~\ref{tab:main} and~\ref{tab:maincirco}). On CIRR official test, R@1 rises by +1.12 points to 54.73, surpassing non-extra-data CLIP and BLIP-2 systems such as MAPNet (54.65) and 7B CIR-LVLM (53.64) while trailing end-to-end fine-tuned 7B ReCALL (55.52); on FashionIQ VAL, category-macro Mean rises by +1.04 points to 65.31 across Dress, Shirt, and Toptee. Crucially, gains transfer without target-domain tuning on this Qwen route (Table~\ref{tab:maincirco}): CIRR-trained \method\ lifts CIRCO test mAP@10 by +0.53 points to 43.73 and reaches 43.01 single-vector mAP@5, exceeding two-stage 7B LamRA-Ret + Rank (42.80) without reranking.

\paragraph{Comparison with reproduced post-hoc adapters.}
Exploiting CIR edit cues on the query side and complementary ranking supervision on the gallery side yields clear advantages over general-purpose post-hoc adapters on identical cached embeddings (Table~\ref{tab:externaladapter}). Complete \method\ (1.35M/1.29M parameters) outperforms 27.41M QuARI-CIR---despite QuARI-CIR's per-query candidate re-projection---by +1.64 on CIRR and +0.98 on FashionIQ, and similarly leads shared-mapping Search-Adaptor (+1.58/+0.87) and online QB-Norm (+1.50/+0.78). Moreover, appending QB-Norm to QDT helps CIRR yet hurts FashionIQ, and appending it to \method\ lowers both benchmarks, showing that online querybank rescaling does not compose additively with folded embedding residuals.

\paragraph{Generality across eight frozen retrievers.}
Bilateral calibration generalizes across six released CIR systems and two general-purpose multimodal encoders without modifying host weights (Table~\ref{tab:plugins}, Figure~\ref{fig:adaptation}). Under the fixed source recipe, complete \method\ improves over the frozen host on 15 of 16 retriever--dataset pairs. Gallery increments over QDT are positive in 14 pairs (all three seeds positive in 12); joint paired resampling of seeds and reference groups yields pointwise 95\% intervals above zero in nine pairs. Three-rate selection in RGCC-LR raises positive gallery means to 15/16; these intervals use the fixed recipe.

Gallery calibration also works independently of QDT: Gallery-only improves 14 of 16 pairs, including +2.26/+3.17 on LinCIR and +1.70/+1.15 on Original Qwen (CIRR/FashionIQ). Complete calibration raises these gains to +5.40/+5.36 and +3.77/+3.31, respectively, supporting complementary use of request-conditioned query shifts and static candidate updates. This benefit is host-dependent: on Original BGE--CIRR, Gallery-only reaches 43.81 versus 43.42 for complete \method. SPN4CIR remains below its CIRR host under either configuration, while TME gains little from gallery learning. These controls separate independent gallery utility from the host-dependent benefit of combining both stages.

\begin{table}[!t]
\centering\footnotesize
\caption{Stage and mechanism ablations on source VAL.}
\label{tab:mechanism}
\setlength{\tabcolsep}{3pt}
\begin{tabular*}{\columnwidth}{@{\extracolsep{\fill}}lrr@{}}
\toprule
Variant&\shortstack{CIRR\\R@1}&\shortstack{FashionIQ\\Mean}\\
\midrule
\multicolumn{3}{@{}l}{\textit{Stage progression and fixed-recipe checks}}\\
Backbone&54.96&64.27\\
Gallery only (zero query overhead)&$55.33\pm0.06$&$64.88\pm0.03$\\
QDT only&$56.28\pm0.11$&$64.95\pm0.28$\\
\method\ (fixed final Epoch-20)&$56.57\pm0.22$&$65.14\pm0.22$\\
\method\ (shared FIQ gallery recipe)&$56.59\pm0.13$&$\mathbf{65.31\pm0.20}$\\
\method\ (full)&$\mathbf{56.65\pm0.11}$&$\mathbf{65.31\pm0.20}$\\
\midrule
\multicolumn{3}{@{}l}{\textit{Score decomposition and target properties}}\\
Query-varying interaction $(q-\mu_q)\delta_g^\top$&$\mathbf{56.65\pm0.12}$&$65.30\pm0.19$\\
Shared candidate prior $\mu_q\delta_g^\top$&$56.30\pm0.13$&$64.97\pm0.26$\\
Angular-only update&$56.58\pm0.19$&$65.01\pm0.22$\\
Radial-only update&$56.28\pm0.11$&$65.10\pm0.16$\\
Norm-weighted MSE ($\|h_j\|_2$ weights)&$56.56\pm0.18$&$65.18\pm0.14$\\
Backbone-guided targets&$56.52\pm0.13$&$65.15\pm0.25$\\
Shuffled image--target pairs&$56.31\pm0.10$&$65.00\pm0.22$\\
w/o gallery bounds $\Pi_{\mathcal C}$&$56.19\pm0.06$&$65.15\pm0.15$\\
\midrule
\multicolumn{3}{@{}l}{\textit{Query calibration controls}}\\
QT (w/o $q-r$)&$55.86\pm0.14$&$65.05\pm0.14$\\
QD (w/o standalone $t$)&$56.26\pm0.20$&$64.88\pm0.04$\\
w/o auxiliary reference score&$55.85\pm0.25$&$64.81\pm0.22$\\
w/o query variance budget&$55.97\pm0.25$&$64.72\pm0.12$\\
\bottomrule
\end{tabular*}
\end{table}

\subsection{Stage Roles and Capacity Placement}\label{sec:stages}
\paragraph{Complementary roles of query and gallery calibration.}
Asymmetric request-time observability naturally divides how the two stages improve retrieval (Tables~\ref{tab:main}--\ref{tab:mechanism}). Observing $(I_r,T)$ per request lets QDT supply the primary directional shift (+0.78 CIRR test R@1, +0.68 FashionIQ Mean, and +0.34 CIRCO test mAP@10), whereas static gallery calibration acts as an offline top-rank tie-breaker---adding a further +0.34, +0.36, and +0.19 on those headline metrics (lifting every CIRCO cutoff in Table~\ref{tab:maincirco}) while leaving broad CIRR recall nearly unchanged. On source VAL, the paired gallery increment over QDT holds with 95\% CIs of $[0.14,0.62]$ on CIRR (rescuing 41.67 vs.\ displacing 26.00 top-1 queries on average) and $[0.16,0.56]$ on FashionIQ, and expands to +1.33 and +1.41 atop QDT on unadapted visual hosts like LinCIR and Original BGE on FashionIQ (Table~\ref{tab:plugins}).

Controlled capacity and optimization checks confirm that second-stage gains arise from candidate-side structure rather than parameter count (Tables~\ref{tab:externaladapter} and~\ref{tab:mechanism}). On the primary host, Gallery-only improves retrieval at zero online candidate cost (+0.37 CIRR, +0.61 FashionIQ VAL), already surpassing Search-Adaptor and QuARI-CIR; atop frozen QDT, static gallery calibration adds +0.37/+0.36, more than tripling the +0.10/+0.10 gain of a parameter-matched second query head (QDT + query residual). Joint two-stage optimization reaches at most $56.48$/$65.10$ on VAL, and joint post-refinement slightly trails staged training on CIRR and CIRCO TEST ($54.68$/$43.71$ vs.\ $54.73$/$43.73$), supporting our staged design.

\paragraph{Query calibration ablations.}
Within QDT, competition regularization and score budgeting are consistently necessary across domains, whereas cue sensitivity reflects dataset structure (Table~\ref{tab:mechanism}, lower). Dropping the $\beta$ reference regularizer, the variance budget $\rho_q$, or the $1.6\times$ pre-clipping gain ($55.90$ CIRR, $64.64$ FashionIQ at unit gain) degrades both benchmarks; by contrast, omitting $q-r$ (QT) primarily hurts reference-preserving CIRR, while omitting standalone $t$ (QD) costs little accuracy and unlocks low-latency cached-reference serving (Section~\ref{sec:deployment}).

\begin{table}[!t]
\centering\scriptsize
\caption{Gallery subspace and supervision ablations on VAL. CIRCO uses CIRR-selected heads without tuning.}
\label{tab:factorial}
\label{tab:learned}
\setlength{\tabcolsep}{2.8pt}
\begin{tabular*}{\columnwidth}{@{\extracolsep{\fill}}lrrr@{}}
\toprule
Variant & \shortstack{CIRR\\R@1} & \shortstack{FashionIQ\\Mean} & \shortstack{CIRCO\\mAP@10}\\
\midrule
QDT only & $56.28\pm0.11$ & $64.95\pm0.28$ & $43.47\pm0.20$\\
\midrule
\multicolumn{4}{@{}l}{\textit{Fixed subspaces}}\\
Task-complement, Regression (\method) & $\mathbf{56.65\pm0.11}$ & $\mathbf{65.31\pm0.20}$ & $\mathbf{43.98\pm0.46}$\\
Task-complement, Direct & $56.62\pm0.30$ & $65.19\pm0.03$ & $43.44\pm0.35$\\
Task-complement, Positive-only targets & $56.35\pm0.08$ & $64.95\pm0.28$ & $43.52\pm0.24$\\
Task-full, Regression & $56.45\pm0.11$ & $65.26\pm0.32$ & $43.57\pm0.25$\\
\quad w/o cross-term$^\dagger$ & $56.44\pm0.16$ & $65.20\pm0.28$ & $43.53\pm0.27$\\
Task-full, Direct & $56.47\pm0.15$ & $65.05\pm0.15$ & $43.26\pm0.09$\\
\quad w/o cross-term$^\dagger$ & $56.46\pm0.12$ & $65.05\pm0.15$ & $43.76\pm0.21$\\
Random-complement, Regression & $56.40\pm0.06$ & $65.11\pm0.22$ & $43.60\pm0.06$\\
Random-complement, Direct & $56.48\pm0.10$ & $65.25\pm0.09$ & $43.71\pm0.09$\\
\midrule
\multicolumn{4}{@{}l}{\textit{Learned directions (direct ranking)}}\\
Direct nonlinear MLP & $56.34\pm0.09$ & $64.92\pm0.26$ & $43.60\pm0.24$\\
Direct linear map & $56.45\pm0.18$ & $65.02\pm0.25$ & $43.43\pm0.38$\\
Direct dual-bound MLP & $56.43\pm0.03$ & $64.92\pm0.25$ & $43.69\pm0.07$\\
\bottomrule
\end{tabular*}
\par\smallskip\begin{minipage}{\columnwidth}\scriptsize $^\dagger$Fixed Task-full head; scoring omits $\Delta_q\Delta_g^\top$ rather than using the folded inner product. No retraining or re-selection.\end{minipage}
\end{table}

\subsection{Why Static Gallery Supervision Works}\label{sec:designanalysis}
\paragraph{Subspace geometry and objective interaction.}
Task-SVD alignment particularly helps one-step regression, while repeated ranking can adapt to random coordinates but forfeits reusable targets (Table~\ref{tab:factorial}). \method\ leads all tested variants in mean VAL score. Under standard folded scoring, Task-complement exceeds Task-full under both objectives; this couples basis, target, and cross-term changes. Within the complement, regression exceeds Random-complement by +0.25 on CIRR and +0.20 on FashionIQ (paired 95\% CIs $[0.03,0.48]$ and $[0.03,0.37]$). Twenty-epoch direct ranking narrows the random-basis gap on FashionIQ and CIRCO; Task-complement, Direct still trails \method\ on CIRCO by $0.55$ (paired CI $[0.13,1.00]$).

Post-hoc cross-term removal from fixed Task-full heads (Table~\ref{tab:factorial}, $\dagger$) changes source VAL by $-0.05$ to $0.00$ points (paired CIs span zero). CIRCO Direct gains $+0.50$ on average (all seeds positive; exploratory seed-and-reference-group 95\% CI $[0.005,1.065]$), whereas Regression changes by $-0.04$ and remains below \method's mean. The transfer effect of post-hoc removal is objective-dependent; \method\ guarantees zero cross-term by construction under standard folded $d$-dimensional scoring.

\paragraph{Ranking feedback beyond positive attraction.}
Full listwise ranking feedback outperforms positive-only attraction across all three benchmarks and every paired seed (Table~\ref{tab:factorial}). At fixed QDT, Task-SVD basis, nonzero-median scaling, bounds, and three-rate selection (epoch-0 eligible), replacing full gradients with positive-only attraction $h_j^+=-(N_q\tau)^{-1}\sum_{i:j\in\mathcal P_i}\pi^+_{ij}(q_{Q,i}U_G^\top)$ lowers retrieval by $0.30$ on CIRR, $0.36$ on FashionIQ, and $0.47$ on CIRCO (paired CIs $[0.06,0.56]$, $[0.16,0.57]$, and $[0.12,0.84]$ for full targets). Mechanistically, dropping competitor repulsion alters both update directions and catalog coverage: positives touch 96.5\% of CIRR training images but only 38.6\% of FashionIQ images, leaving unselected items at zero so most FashionIQ runs retain initialization (unit-direction scaling on seed 12 selects the same scores). Competitor terms thus jointly supply discriminative directions and catalog-wide supervision, while permuting image--target pairs erases gains (+0.34 CIRR and +0.31 FashionIQ advantage for intact targets; CIs $[0.09,0.60]$ and $[0.11,0.51]$; Table~\ref{tab:mechanism}), confirming image-specific alignment.

\paragraph{Directional alignment, query interaction, and stability.}
Gallery regression improves held-out ranking without requiring low reconstruction error or relying on a static popularity bias. Consistent with Eq.~\eqref{eq:fiterror}, fitted predictors reduce uncentered squared target error by only 6\%--11\% ($0.94\text{--}0.97$ relative Frobenius error), yet reliably achieve negative directional inner products $\langle H,\widehat A\rangle_F$---lowering empirical TRAIN ranking loss from $3.004\to 2.960$ on CIRR and $4.635\to 4.368$ on FashionIQ ($2.568$ and $1.676$ under oracle $A^*$)---and outperform $\|h_j\|_2$- or $\|h_j\|_2^2$-weighted MSE ($56.53$/$65.01$ for squared weights) as well as radial-only updates (Table~\ref{tab:mechanism}). Decomposing shifts around the mean calibrated TRAIN query $\mu_q$,
\begin{equation}
q\delta_g^\top=\mu_q\delta_g^\top+(q-\mu_q)\delta_g^\top,\label{eq:decomp}
\end{equation}
further confirms that the query-invariant prior $\mu_q\delta_g^\top$ reverts near QDT, whereas the query-varying interaction $(q-\mu_q)\delta_g^\top$ reproduces full \method\ on both datasets and cuts FashionIQ top-10 hubness skewness by 19\% ($1.292\to 1.039$).

These gains remain stable across feasibility constraints, hyperparameter choices, and deduplication checks. Removing $\Pi_{\mathcal C}$ degrades both benchmarks (Table~\ref{tab:mechanism}; on FashionIQ, norm-only, score-only, and joint bounds reach $65.29$, $65.32$, and $65.31$ vs.\ $65.15$ unbounded, acting as a shared safety envelope). Second-stage gains also persist without checkpoint selection at Epoch~20, under cross-dataset recipe transfer ($56.59$ CIRR and $65.02$ FashionIQ without retuning), across nearby ranks ($k_g\in\{32,64,128\}$ on CIRR and $\{64,128,192\}$ on FashionIQ vary within $0.12$ points), and on SHA-256 byte-disjoint subsets (4,089 CIRR and 5,243 FashionIQ queries: $+0.38$ and $+0.34$ over QDT, paired CIs $[0.13,0.64]$ and $[0.12,0.56]$), retaining gains after removing byte-identical images.

\begin{table}[!t]
\centering\footnotesize
\caption{Same-space objective comparison (mean $\pm$ SD over three seeds).}
\label{tab:matchedobjectives}
\setlength{\tabcolsep}{3pt}
\begin{tabular*}{\columnwidth}{@{\extracolsep{\fill}}lrr@{}}\toprule
Method&VAL&TEST\\\midrule
\multicolumn{3}{@{}l}{\textit{CIRR R@1}}\\
QDT only&$56.28\pm0.11$&$54.39\pm0.52$\\
Task-SVD Direct&$56.62\pm0.30$&$54.63\pm0.29$\\
\method&$\mathbf{56.65\pm0.11}$&$\mathbf{54.73\pm0.42}$\\
\addlinespace[3pt]
\multicolumn{3}{@{}l}{\textit{CIRCO mAP@10}}\\
QDT only&$43.47\pm0.20$&$43.54\pm0.19$\\
Task-SVD Direct&$43.44\pm0.35$&$43.46\pm0.15$\\
\method&$\mathbf{43.98\pm0.46}$&$\mathbf{43.73\pm0.19}$\\
\bottomrule\end{tabular*}
\end{table}

\begin{table}[!t]
\centering\footnotesize
\caption{Gallery training on RTX 4090. Upper: single-rate 20-epoch fitting; lower: VAL quality under 3-rate search budgets.}
\label{tab:efficientdirect}
\setlength{\tabcolsep}{1.8pt}
\begin{tabular*}{\columnwidth}{@{\extracolsep{\fill}}lrrrrrr@{}}\toprule
Method&VAL score&Prep&Fit&Total&GiB&$t_{.20}/t_{.30}$\\\midrule
\multicolumn{7}{@{}l}{\textit{CIRR VAL R@1}}\\
Cached full&$56.62\pm0.30$&7.82&7.60&$15.42\pm0.54$&3.37&10.9 / 11.9\\
Sampled 256&$56.45\pm0.06$&7.94&7.92&$15.86\pm0.71$&3.37&NR / NR\\
Sampled 2,048&$56.51\pm0.13$&7.71&7.72&$15.43\pm0.40$&3.38&11.8 / NR\\
\method&$\mathbf{56.65\pm0.11}$&\textbf{7.69}&\textbf{2.19}&$\mathbf{9.87\pm0.14}$&\textbf{1.59}&\textbf{8.8 / 9.7}\\
\addlinespace[3pt]
\multicolumn{7}{@{}l}{\textit{FashionIQ VAL Mean}}\\
Cached full&$65.19\pm0.03$&10.30&55.70&$66.00\pm1.19$&6.56&54.2 / NR\\
Sampled 256&$65.07\pm0.10$&10.30&39.58&$49.88\pm1.81$&6.56&NR / NR\\
Sampled 2,048&$65.13\pm0.03$&10.12&40.93&$51.05\pm1.38$&6.57&50.3 / NR\\
\method&$\mathbf{65.31\pm0.20}$&\textbf{10.08}&\textbf{8.09}&$\mathbf{18.17\pm0.55}$&\textbf{3.44}&\textbf{12.6 / 15.0}\\
\bottomrule\end{tabular*}
\par\vspace{3pt}
\begin{tabular*}{\columnwidth}{@{\extracolsep{\fill}}lrrrr@{}}\toprule
&\multicolumn{2}{c}{CIRR VAL R@1}&\multicolumn{2}{c}{FashionIQ VAL Mean}\\
\cmidrule(lr){2-3}\cmidrule(lr){4-5}
Budget (s)&Cached full&\method&Cached full&\method\\\midrule
15&$56.46\pm0.20$&$\mathbf{56.59\pm0.08}$&$64.99\pm0.21$&$\mathbf{65.01\pm0.20}$\\
45&$56.62\pm0.30$&$\mathbf{56.71\pm0.20}$&$65.10\pm0.14$&$\mathbf{65.27\pm0.23}$\\
120&$56.65\pm0.25$&$\mathbf{56.71\pm0.20}$&$65.15\pm0.07$&$\mathbf{65.31\pm0.20}$\\
\bottomrule\end{tabular*}
\par\smallskip\begin{minipage}{\columnwidth}\scriptsize Times are means in seconds on resident features; Total includes SD; $t_{.20}/t_{.30}$: time to $+0.20/+0.30$~pp over QDT (NR: not reached). Upper timings exclude validation/checkpoint I/O; lower search budgets include preparation, round-robin 3-rate fitting, validation, and in-memory checkpoint retention.\end{minipage}
\end{table}

\begin{figure}[!t]
\centering
\includegraphics[width=0.82\columnwidth]{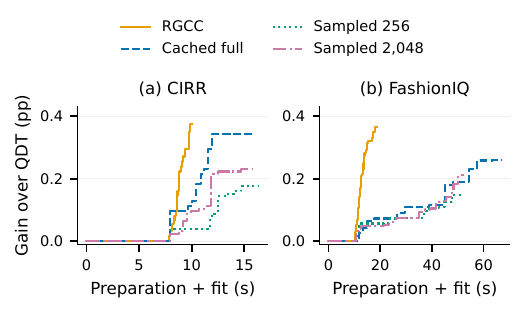}
\caption{Validation gain vs.\ preparation-plus-fitting time in the shared Task-SVD space (isolated RTX 4090, three-seed mean). \method\ reaches $+0.20$~pp sooner on both datasets and alone reaches $+0.30$~pp on FashionIQ.}
\Description{Two line plots for CIRR and FashionIQ showing gain over QDT versus preparation plus fitting time in seconds for RGCC, Cached full, Sampled 256, and Sampled 2,048.}
\label{fig:trajectory}
\end{figure}

\subsection{Target Reuse and Training Efficiency}\label{sec:efficiency}
\paragraph{Controlled objective quality.}
Converting listwise ranking derivatives into fixed per-image targets preserves source retrieval quality while improving zero-tuning transfer on the primary Qwen route (Table~\ref{tab:matchedobjectives}). Under identical QDT, Task-SVD basis, predictor capacity, and 20-epoch budgets, target regression achieves similar measured CIRR test quality to Task-SVD Direct (54.73 vs.\ 54.63 R@1; 84.02 vs.\ 84.14 R@5) and outperforms it on zero-tuning CIRR-to-CIRCO transfer across both splits (+0.55 VAL and +0.27 official TEST mAP@10, positive in all three per-seed submissions; TEST servers return aggregate scores only). A matched 20-epoch, three-rate check on CIRR-fine-tuned BGE (Epoch-8 weights, distinct from Original BGE) likewise lifts VAL R@1 by +0.30 over QDT and achieves similar quality to direct ranking ($55.00$ vs.\ $55.02$, $\Delta=-0.02$, CI $[-0.26,0.21]$), confirming source-quality retention while scoping the transfer gain to this Qwen route.

\paragraph{Repeated-fitting speedups and budgeted sweeps.}
Decoupling predictor fitting from query--candidate scoring substantially accelerates both single-run training and multi-rate hyperparameter sweeps on resident features (Figure~\ref{fig:trajectory}, Table~\ref{tab:efficientdirect}). Once one-time Task-SVD targets are prepared ($7.69$~s on CIRR, $10.08$~s on FashionIQ), 20-epoch regression visits only image embeddings---finishing in $2.19$~s and $8.09$~s ($3.5\times$ and $6.9\times$ faster fitting than cached full-gallery ranking at roughly half the peak VRAM), whereas candidate-sampled ranking still scores query--candidate pairs every minibatch and never reaches $+0.30$~pp. Amortizing target preparation across three learning rates cuts total sweep wall time from $30.6\to 14.3$~s on CIRR ($2.1\times$) and $177.4\to 34.4$~s on FashionIQ ($5.2\times$), verifying Eq.~\eqref{eq:scaling} as query count scales preparation alone.

Even when preparation is not pre-amortized, target regression leads across strict 15-, 45-, and 120-second end-to-end search budgets covering fresh setup, round-robin three-rate training, validation, and in-memory checkpointing (Table~\ref{tab:efficientdirect}, lower). Fast regression evaluates all three rates within $45$~s on CIRR (reaching $56.71$ vs.\ $56.65$ for single-rate fitting), while Cached full narrows the CIRR gap only at $120$~s. Once target-construction settings (QDT, training data, $\tau$, $U_G$, $c$, $\gamma$, and $\rho_g$) are fixed, targets reuse across predictor learning rates, widths, and initializations.

\subsection{Indexing Compatibility and Serving Latency}\label{sec:deployment}
\begin{table}[!t]
\centering\footnotesize
\caption{Exact and ANN retrieval on VAL (mean $\pm$ SD). $\Delta_G$ is the paired gallery gain over QDT.}
\label{tab:ann}
\setlength{\tabcolsep}{2.4pt}
\begin{tabular*}{\columnwidth}{@{\extracolsep{\fill}}llrrr@{}}\toprule
Index&Dataset&QDT&\method&$\Delta_G$\\\midrule
Exact&CIRR&$56.28\pm0.11$&$\mathbf{56.65\pm0.11}$&$+0.37\pm0.03$\\
&FIQ&$64.95\pm0.28$&$\mathbf{65.31\pm0.20}$&$+0.36\pm0.16$\\
&CIRCO&$43.47\pm0.20$&$\mathbf{43.98\pm0.46}$&$+0.51\pm0.66$\\
\midrule
HNSW&CIRR&$56.27\pm0.10$&$\mathbf{56.65\pm0.11}$&$+0.38\pm0.02$\\
&FIQ&$64.91\pm0.28$&$\mathbf{65.30\pm0.20}$&$+0.39\pm0.17$\\
&CIRCO&$43.47\pm0.20$&$\mathbf{43.98\pm0.46}$&$+0.51\pm0.66$\\
\midrule
PQ+100&CIRR&$56.14\pm0.11$&$\mathbf{56.54\pm0.13}$&$+0.40\pm0.04$\\
&FIQ&$61.95\pm0.30$&$\mathbf{62.17\pm0.14}$&$+0.22\pm0.23$\\
&CIRCO&$39.91\pm0.28$&$\mathbf{40.39\pm0.15}$&$+0.48\pm0.17$\\
\bottomrule\end{tabular*}
\par\vspace{3pt}
\begin{tabular*}{\columnwidth}{@{\extracolsep{\fill}}lrrr@{}}\toprule
Storage (MiB)&HNSW&PQ RAM&FP32 store\\\midrule
CIRR&18.54&2.41&17.95\\
FashionIQ&125.40&8.57&121.38\\
CIRCO&996.12&12.48&964.08\\
\bottomrule\end{tabular*}
\end{table}

\paragraph{Offline folding and ANN index compatibility.}
Offline folding keeps gallery calibration lightweight during index updates and fully compatible with standard uncompressed ANN search (Table~\ref{tab:ann}). Within complete disk-to-checkpoint cached-feature workflows ($483.8$~s on CIRR and $976.4$~s on FashionIQ, covering feature loading, integrity checks, QDT, validation, and saving), gallery stages take just $44.0$~s and $82.6$~s. Single-vector folding updates all 2,297 CIRR and 15,536 FashionIQ vectors in $1.83$/$19.94$~ms with zero online candidate compute; on 32-token SPRC, Eq.~\eqref{eq:multivec} folds algebraically while our measured scorer adds image-level coefficients ($0.69$~MiB/$0.11$~ms on CIRR; $7.84$~MiB/$0.43$~ms on FIQ, batch 128).

Rebuilding uncompressed HNSW indexes ($M=32$, efConstruction $=100$, efSearch $=256$) over folded vectors closely matches exact-search increments---including $+0.51$ mAP@10 on CIRCO's 123,403-image gallery---and retains positive gallery gains across all tested efSearch settings (32--256) at identical memory footprints (Table~\ref{tab:ann}). Under $128\times$ vector-code compression via 64-byte IVF-PQ (nprobe $=32/64/64$), quantization noise preserves $+1.42$ on CIRR ($33.26\to 34.68$) but masks small candidate shifts on FashionIQ ($54.57\to 54.53$) and CIRCO ($25.44\to 24.27$). Adding Top-100 folded-vector reranking restores consistent positive gallery increments across all three benchmarks, pairing compact RAM codes with an FP32 vector store without fully restoring exact recall.

\begin{table}[!t]
\centering\footnotesize
\caption{VAL quality and end-to-end query latency (ms).}
\label{tab:encoderlatency}
\setlength{\tabcolsep}{3pt}
\begin{tabular*}{\columnwidth}{@{\extracolsep{\fill}}llrrr@{}}\toprule
VAL metric & Configuration & Score & Cached $r$ & New $r$\\\midrule
CIRR R@1 & Frozen Host & 54.96 & 129.136 & \textbf{129.136}$^\ast$\\
 & QD + gallery (no text $t$) & $56.49\pm0.17$ & \textbf{128.023} & 240.265\\
 & Full \method & $\mathbf{56.65\pm0.11}$ & 183.081 & 282.733\\
\midrule
FIQ Mean & Frozen Host & 64.27 & 105.974 & \textbf{105.974}$^\ast$\\
 & QD + gallery (no text $t$) & $65.16\pm0.04$ & \textbf{104.511} & 199.128\\
 & Full \method & $\mathbf{65.31\pm0.20}$ & 160.490 & 247.915\\
\bottomrule\end{tabular*}
\par\smallskip\begin{minipage}{\columnwidth}\scriptsize Scores: mean $\pm$ SD; latencies: medians on an isolated RTX 4090, batch 1: three repeats of 32 queries in rotated order (seed 12), covering image load, encoding, transfer, and exact search. $^\ast$Frozen Host and Gallery-only (55.33/64.88) encode $(I_r,T)$ once.\end{minipage}
\end{table}

\paragraph{Online serving operating points.}
Because offline folding eliminates online candidate computation, under a fixed search configuration additional online adaptation overhead lies on the query side (Table~\ref{tab:encoderlatency}). Gallery-only retains the single-pass host encoder and its exact latency while still outperforming standalone external adapters. When catalog reference embeddings are pre-cached ($17.95$~MiB on CIRR and $121.38$~MiB on FashionIQ VAL, encoding on cache misses), two-input QD + gallery omits standalone text encoding to match host median latency while retaining 91\% and 86\% of full two-stage source gains. On the primary host, full \method\ delivers peak accuracy when standalone reference and text passes are affordable.

\section{Conclusion}
We presented \method, a budgeted two-stage framework that calibrates both multimodal queries and static gallery vectors for frozen composed image retrieval. Variance-budgeted query calibration (QDT) exploits request-time reference and text signals to establish calibrated cross-query competition weights, while complementary ranking-gradient projection condenses cross-query listwise feedback into reusable per-image regression targets whose single-vector predictions fold offline into native $d$-dimensional indexes. Together, the two stages improve retrieval by +1.12 CIRR test R@1, +1.04 FashionIQ validation Mean, and +0.53 zero-tuning Qwen CIRCO test mAP@10 over a task-adapted 2B host, surpass reproduced post-hoc adapters, and generalize across 15 of 16 frozen retriever--dataset pairs. At fixed query and Task-SVD geometry, target regression achieves similar measured source retrieval quality to direct listwise ranking while cutting resident-feature three-rate gallery sweeps by 2.1--5.2$\times$ at half the peak VRAM and leading across 15--120~s search budgets.

Measured static gallery increments are smaller on backbones already extensively fine-tuned on target CIR triplets, target reuse applies once query calibration geometry is fixed, and high-ratio product quantization still requires shortlist vector rescoring to preserve fine-grained candidate shifts. Extending ranking-gradient target projection to quantization-aware training and broader cross-domain transfer routes is a promising direction for future work.

\FloatBarrier
\begin{acks}
This work was supported by the National Natural Science Foundation of China (U22B2061), the National Key R\&D Program of China (2022YFB4300603), and the Natural Science Foundation of Sichuan, China (2026NSFSC0429).
\end{acks}

\bibliographystyle{ACM-Reference-Format}
\bibliography{references_compact}

%%% -*-BibTeX-*-
%%% Do NOT edit. File created by BibTeX with style
%%% ACM-Reference-Format-Journals [18-Jan-2012].

\begin{thebibliography}{41}

%%% ====================================================================
%%% NOTE TO THE USER: you can override these defaults by providing
%%% customized versions of any of these macros before the \bibliography
%%% command.  Each of them MUST provide its own final punctuation,
%%% except for \shownote{} and \showURL{}.  The latter two
%%% do not use final punctuation, in order to avoid confusing it with
%%% the Web address.
%%%
%%% To suppress output of a particular field, define its macro to expand
%%% to an empty string, or better, \unskip, like this:
%%%
%%% \newcommand{\showURL}[1]{\unskip}   % LaTeX syntax
%%%
%%% \def \showURL #1{\unskip}           % plain TeX syntax
%%%
%%% ====================================================================

\ifx \showCODEN    \undefined \def \showCODEN     #1{\unskip}     \fi
\ifx \showISBNx    \undefined \def \showISBNx     #1{\unskip}     \fi
\ifx \showISBNxiii \undefined \def \showISBNxiii  #1{\unskip}     \fi
\ifx \showISSN     \undefined \def \showISSN      #1{\unskip}     \fi
\ifx \showLCCN     \undefined \def \showLCCN      #1{\unskip}     \fi
\ifx \shownote     \undefined \def \shownote      #1{#1}          \fi
\ifx \showarticletitle \undefined \def \showarticletitle #1{#1}   \fi
\ifx \showURL      \undefined \def \showURL       {\relax}        \fi
% The following commands are used for tagged output and should be
% invisible to TeX
\providecommand\bibfield[2]{#2}
\providecommand\bibinfo[2]{#2}
\providecommand\natexlab[1]{#1}
\providecommand\showeprint[2][]{arXiv:#2}

\bibitem[Bai et~al\mbox{.}(2024)]%
        {bai2024sprc}
\bibfield{author}{\bibinfo{person}{Yang Bai}, \bibinfo{person}{Xinxing Xu},
  \bibinfo{person}{Yong Liu}, \bibinfo{person}{Salman Khan},
  \bibinfo{person}{Fahad Khan}, \bibinfo{person}{Wangmeng Zuo},
  \bibinfo{person}{Rick Siow~Mong Goh}, {and} \bibinfo{person}{Chun-Mei Feng}.}
  \bibinfo{year}{2024}\natexlab{}.
\newblock \showarticletitle{Sentence-level Prompts Benefit Composed Image
  Retrieval}. In \bibinfo{booktitle}{\emph{International Conference on Learning
  Representations}}.
\newblock


\bibitem[Baldrati et~al\mbox{.}(2023)]%
        {baldrati2023searle}
\bibfield{author}{\bibinfo{person}{Alberto Baldrati}, \bibinfo{person}{Lorenzo
  Agnolucci}, \bibinfo{person}{Marco Bertini}, {and}
  \bibinfo{person}{Alberto~Del Bimbo}.} \bibinfo{year}{2023}\natexlab{}.
\newblock \showarticletitle{Zero-Shot Composed Image Retrieval with Textual
  Inversion}. In \bibinfo{booktitle}{\emph{IEEE/CVF International Conference on
  Computer Vision}}. \bibinfo{pages}{15338--15347}.
\newblock


\bibitem[Baldrati et~al\mbox{.}(2024)]%
        {baldrati2024clip4cir}
\bibfield{author}{\bibinfo{person}{Alberto Baldrati}, \bibinfo{person}{Marco
  Bertini}, \bibinfo{person}{Tiberio Uricchio}, {and} \bibinfo{person}{Alberto
  {Del Bimbo}}.} \bibinfo{year}{2024}\natexlab{}.
\newblock \showarticletitle{Composed Image Retrieval using Contrastive Learning
  and Task-oriented {CLIP}-based Features}.
\newblock \bibinfo{journal}{\emph{ACM Transactions on Multimedia Computing,
  Communications, and Applications}} \bibinfo{volume}{20}, \bibinfo{number}{3}
  (\bibinfo{year}{2024}), \bibinfo{pages}{1--24}.
\newblock
\href{https://doi.org/10.1145/3617597}{doi:\nolinkurl{10.1145/3617597}}


\bibitem[Bogolin et~al\mbox{.}(2022)]%
        {bogolin2022qbnorm}
\bibfield{author}{\bibinfo{person}{Simion-Vlad Bogolin}, \bibinfo{person}{Ioana
  Croitoru}, \bibinfo{person}{Hailin Jin}, \bibinfo{person}{Yang Liu}, {and}
  \bibinfo{person}{Samuel Albanie}.} \bibinfo{year}{2022}\natexlab{}.
\newblock \showarticletitle{Cross Modal Retrieval With Querybank
  Normalisation}. In \bibinfo{booktitle}{\emph{IEEE/CVF Conference on Computer
  Vision and Pattern Recognition}}. \bibinfo{pages}{5194--5205}.
\newblock


\bibitem[Burges(2010)]%
        {burges2010lambdamart}
\bibfield{author}{\bibinfo{person}{Christopher J.~C. Burges}.}
  \bibinfo{year}{2010}\natexlab{}.
\newblock \bibinfo{booktitle}{\emph{From {RankNet} to {LambdaRank} to
  {LambdaMART}: An Overview}}.
\newblock \bibinfo{type}{{T}echnical {R}eport} MSR-TR-2010-82.
  \bibinfo{institution}{Microsoft Research}.
\newblock
\urldef\tempurl%
\url{https://www.microsoft.com/en-us/research/publication/from-ranknet-to-lambdarank-to-lambdamart-an-overview/}
\showURL{%
\tempurl}


\bibitem[Byun et~al\mbox{.}(2025)]%
        {byun2025rtd}
\bibfield{author}{\bibinfo{person}{Jaeseok Byun}, \bibinfo{person}{Seokhyeon
  Jeong}, \bibinfo{person}{Wonjae Kim}, \bibinfo{person}{Sanghyuk Chun}, {and}
  \bibinfo{person}{Taesup Moon}.} \bibinfo{year}{2025}\natexlab{}.
\newblock \showarticletitle{An Efficient Post-hoc Framework for Reducing Task
  Discrepancy of Text Encoders for Composed Image Retrieval}. In
  \bibinfo{booktitle}{\emph{IEEE/CVF International Conference on Computer
  Vision}}. \bibinfo{pages}{3895--3904}.
\newblock


\bibitem[Chen et~al\mbox{.}(2026)]%
        {chen2026intent}
\bibfield{author}{\bibinfo{person}{Zhiwei Chen}, \bibinfo{person}{Yupeng Hu},
  \bibinfo{person}{Zhiheng Fu}, \bibinfo{person}{Zixu Li},
  \bibinfo{person}{Jiale Huang}, \bibinfo{person}{Qinlei Huang}, {and}
  \bibinfo{person}{Yinwei Wei}.} \bibinfo{year}{2026}\natexlab{}.
\newblock \showarticletitle{{INTENT}: Invariance and Discrimination-aware Noise
  Mitigation for Robust Composed Image Retrieval}.
\newblock \bibinfo{journal}{\emph{Proceedings of the AAAI Conference on
  Artificial Intelligence}} \bibinfo{volume}{40}, \bibinfo{number}{25}
  (\bibinfo{year}{2026}), \bibinfo{pages}{20463--20471}.
\newblock
\href{https://doi.org/10.1609/aaai.v40i25.39181}{doi:\nolinkurl{10.1609/aaai.v40i25.39181}}


\bibitem[Delmas et~al\mbox{.}(2022)]%
        {delmas2022artemis}
\bibfield{author}{\bibinfo{person}{Ginger Delmas}, \bibinfo{person}{Rafael~S.
  Rezende}, \bibinfo{person}{Gabriela Csurka}, {and} \bibinfo{person}{Diane
  Larlus}.} \bibinfo{year}{2022}\natexlab{}.
\newblock \showarticletitle{{ARTEMIS}: Attention-based Retrieval with
  Text-Explicit Matching and Implicit Similarity}. In
  \bibinfo{booktitle}{\emph{International Conference on Learning
  Representations}}.
\newblock


\bibitem[Feng et~al\mbox{.}(2024)]%
        {liu2024spn}
\bibfield{author}{\bibinfo{person}{Zhangchi Feng}, \bibinfo{person}{Richong
  Zhang}, {and} \bibinfo{person}{Zhijie Nie}.} \bibinfo{year}{2024}\natexlab{}.
\newblock \showarticletitle{Improving Composed Image Retrieval via Contrastive
  Learning with Scaling Positives and Negatives}. In
  \bibinfo{booktitle}{\emph{Proceedings of the 32nd ACM International
  Conference on Multimedia}}. \bibinfo{publisher}{ACM},
  \bibinfo{pages}{1632--1641}.
\newblock
\href{https://doi.org/10.1145/3664647.3680808}{doi:\nolinkurl{10.1145/3664647.3680808}}


\bibitem[Friedman(2001)]%
        {friedman2001gradient}
\bibfield{author}{\bibinfo{person}{Jerome~H. Friedman}.}
  \bibinfo{year}{2001}\natexlab{}.
\newblock \showarticletitle{Greedy Function Approximation: A Gradient Boosting
  Machine}.
\newblock \bibinfo{journal}{\emph{The Annals of Statistics}}
  \bibinfo{volume}{29}, \bibinfo{number}{5} (\bibinfo{year}{2001}),
  \bibinfo{pages}{1189--1232}.
\newblock
\href{https://doi.org/10.1214/aos/1013203451}{doi:\nolinkurl{10.1214/aos/1013203451}}


\bibitem[Fu et~al\mbox{.}(2026)]%
        {fu2026airknow}
\bibfield{author}{\bibinfo{person}{Zhiheng Fu}, \bibinfo{person}{Yupeng Hu},
  \bibinfo{person}{Qianyun Yang}, \bibinfo{person}{Shiqi Zhang},
  \bibinfo{person}{Zhiwei Chen}, {and} \bibinfo{person}{Zixu Li}.}
  \bibinfo{year}{2026}\natexlab{}.
\newblock \showarticletitle{{Air-Know}: Arbiter-Calibrated
  Knowledge-Internalizing Robust Network for Composed Image Retrieval}. In
  \bibinfo{booktitle}{\emph{IEEE/CVF Conference on Computer Vision and Pattern
  Recognition}}. \bibinfo{pages}{2658--2670}.
\newblock


\bibitem[Gu et~al\mbox{.}(2024)]%
        {gu2024lincir}
\bibfield{author}{\bibinfo{person}{Geonmo Gu}, \bibinfo{person}{Sanghyuk Chun},
  \bibinfo{person}{Wonjae Kim}, \bibinfo{person}{Yoohoon Kang}, {and}
  \bibinfo{person}{Sangdoo Yun}.} \bibinfo{year}{2024}\natexlab{}.
\newblock \showarticletitle{Language-only Training of Zero-shot Composed Image
  Retrieval}. In \bibinfo{booktitle}{\emph{IEEE/CVF Conference on Computer
  Vision and Pattern Recognition}}. \bibinfo{pages}{13225--13234}.
\newblock


\bibitem[Jiang et~al\mbox{.}(2024)]%
        {jiang2024cala}
\bibfield{author}{\bibinfo{person}{Xintong Jiang}, \bibinfo{person}{Yaxiong
  Wang}, \bibinfo{person}{Mengjian Li}, \bibinfo{person}{Yujiao Wu},
  \bibinfo{person}{Bingwen Hu}, {and} \bibinfo{person}{Xueming Qian}.}
  \bibinfo{year}{2024}\natexlab{}.
\newblock \showarticletitle{{CaLa}: Complementary Association Learning for
  Augmenting Composed Image Retrieval}. In
  \bibinfo{booktitle}{\emph{Proceedings of ACM SIGIR}}.
  \bibinfo{publisher}{ACM}, \bibinfo{pages}{2177--2187}.
\newblock
\href{https://doi.org/10.1145/3626772.3657823}{doi:\nolinkurl{10.1145/3626772.3657823}}


\bibitem[Jiang et~al\mbox{.}(2025)]%
        {jiang2024vlm2vec}
\bibfield{author}{\bibinfo{person}{Ziyan Jiang}, \bibinfo{person}{Rui Meng},
  \bibinfo{person}{Xinyi Yang}, \bibinfo{person}{Semih Yavuz},
  \bibinfo{person}{Yingbo Zhou}, {and} \bibinfo{person}{Wenhu Chen}.}
  \bibinfo{year}{2025}\natexlab{}.
\newblock \showarticletitle{{VLM2Vec}: Training Vision-Language Models for
  Massive Multimodal Embedding Tasks}. In
  \bibinfo{booktitle}{\emph{International Conference on Learning
  Representations}}.
\newblock


\bibitem[Kedem et~al\mbox{.}(2012)]%
        {kedem2012nonlinear}
\bibfield{author}{\bibinfo{person}{Dor Kedem}, \bibinfo{person}{Stephen Tyree},
  \bibinfo{person}{Fei Sha}, \bibinfo{person}{Gert~R. Lanckriet}, {and}
  \bibinfo{person}{Kilian~Q. Weinberger}.} \bibinfo{year}{2012}\natexlab{}.
\newblock \showarticletitle{Non-linear Metric Learning}. In
  \bibinfo{booktitle}{\emph{Advances in Neural Information Processing
  Systems}}, Vol.~\bibinfo{volume}{25}.
\newblock


\bibitem[Kwak et~al\mbox{.}(2025)]%
        {kwak2025qure}
\bibfield{author}{\bibinfo{person}{Jaehyun Kwak}, \bibinfo{person}{Ramahdani
  Muhammad~Izaaz Inhar}, \bibinfo{person}{Se-Young Yun}, {and}
  \bibinfo{person}{Sung-Ju Lee}.} \bibinfo{year}{2025}\natexlab{}.
\newblock \showarticletitle{{QuRe}: Query-Relevant Retrieval through Hard
  Negative Sampling in Composed Image Retrieval}. In
  \bibinfo{booktitle}{\emph{Proceedings of the 42nd International Conference on
  Machine Learning}} \emph{(\bibinfo{series}{Proceedings of Machine Learning
  Research}, Vol.~\bibinfo{volume}{267})}. \bibinfo{publisher}{PMLR},
  \bibinfo{pages}{32063--32077}.
\newblock


\bibitem[Li et~al\mbox{.}(2026b)]%
        {li2026qwenembedding}
\bibfield{author}{\bibinfo{person}{Mingxin Li}, \bibinfo{person}{Yanzhao
  Zhang}, \bibinfo{person}{Dingkun Long}, \bibinfo{person}{Keqin Chen},
  \bibinfo{person}{Sibo Song}, \bibinfo{person}{Shuai Bai},
  \bibinfo{person}{Zhibo Yang}, \bibinfo{person}{Pengjun Xie},
  \bibinfo{person}{An Yang}, \bibinfo{person}{Dayiheng Liu},
  \bibinfo{person}{Jingren Zhou}, {and} \bibinfo{person}{Junyang Lin}.}
  \bibinfo{year}{2026}\natexlab{b}.
\newblock \bibinfo{title}{{Qwen3-VL-Embedding} and {Qwen3-VL-Reranker}: A
  Unified Framework for State-of-the-Art Multimodal Retrieval and Ranking}.
\newblock \bibinfo{howpublished}{arXiv preprint}.
\newblock
\urldef\tempurl%
\url{https://arxiv.org/abs/2601.04720}
\showURL{%
\tempurl}
\newblock
\shownote{arXiv:2601.04720}.


\bibitem[Li et~al\mbox{.}(2025a)]%
        {li2025tme}
\bibfield{author}{\bibinfo{person}{Shuxian Li}, \bibinfo{person}{Changhao He},
  \bibinfo{person}{Xiting Liu}, \bibinfo{person}{Joey~Tianyi Zhou},
  \bibinfo{person}{Xi Peng}, {and} \bibinfo{person}{Peng Hu}.}
  \bibinfo{year}{2025}\natexlab{a}.
\newblock \showarticletitle{Learning with Noisy Triplet Correspondence for
  Composed Image Retrieval}. In \bibinfo{booktitle}{\emph{IEEE/CVF Conference
  on Computer Vision and Pattern Recognition}}. \bibinfo{pages}{19628--19637}.
\newblock


\bibitem[Li et~al\mbox{.}(2025b)]%
        {li2025ipcir}
\bibfield{author}{\bibinfo{person}{You Li}, \bibinfo{person}{Fan Ma}, {and}
  \bibinfo{person}{Yi Yang}.} \bibinfo{year}{2025}\natexlab{b}.
\newblock \showarticletitle{Imagine and Seek: Improving Composed Image
  Retrieval with an Imagined Proxy}. In \bibinfo{booktitle}{\emph{IEEE/CVF
  Conference on Computer Vision and Pattern Recognition}}.
  \bibinfo{pages}{3984--3993}.
\newblock


\bibitem[Li et~al\mbox{.}(2026a)]%
        {li2026conesep}
\bibfield{author}{\bibinfo{person}{Zixu Li}, \bibinfo{person}{Yupeng Hu},
  \bibinfo{person}{Zhiwei Chen}, \bibinfo{person}{Mingyu Zhang},
  \bibinfo{person}{Zhiheng Fu}, {and} \bibinfo{person}{Liqiang Nie}.}
  \bibinfo{year}{2026}\natexlab{a}.
\newblock \showarticletitle{{ConeSep}: Cone-based Robust Noise-Unlearning
  Compositional Network for Composed Image Retrieval}. In
  \bibinfo{booktitle}{\emph{IEEE/CVF Conference on Computer Vision and Pattern
  Recognition}}. \bibinfo{pages}{16897--16909}.
\newblock


\bibitem[Li et~al\mbox{.}(2025c)]%
        {li2025moa}
\bibfield{author}{\bibinfo{person}{Zhe Li}, \bibinfo{person}{Lei Zhang},
  \bibinfo{person}{Kun Zhang}, \bibinfo{person}{Weidong Chen},
  \bibinfo{person}{Yongdong Zhang}, {and} \bibinfo{person}{Zhendong Mao}.}
  \bibinfo{year}{2025}\natexlab{c}.
\newblock \showarticletitle{Rethinking Pseudo Word Learning in Zero-Shot
  Composed Image Retrieval: From an Object-Aware Perspective}. In
  \bibinfo{booktitle}{\emph{Proceedings of ACM SIGIR}}.
  \bibinfo{publisher}{ACM}, \bibinfo{pages}{833--843}.
\newblock
\href{https://doi.org/10.1145/3726302.3730074}{doi:\nolinkurl{10.1145/3726302.3730074}}


\bibitem[Lin et~al\mbox{.}(2024)]%
        {lin2024fti4cir}
\bibfield{author}{\bibinfo{person}{Haoqiang Lin}, \bibinfo{person}{Haokun Wen},
  \bibinfo{person}{Xuemeng Song}, \bibinfo{person}{Meng Liu},
  \bibinfo{person}{Yupeng Hu}, {and} \bibinfo{person}{Liqiang Nie}.}
  \bibinfo{year}{2024}\natexlab{}.
\newblock \showarticletitle{Fine-grained Textual Inversion Network for
  Zero-Shot Composed Image Retrieval}. In \bibinfo{booktitle}{\emph{Proceedings
  of ACM SIGIR}}. \bibinfo{publisher}{ACM}, \bibinfo{pages}{240--250}.
\newblock
\href{https://doi.org/10.1145/3626772.3657831}{doi:\nolinkurl{10.1145/3626772.3657831}}


\bibitem[Liu et~al\mbox{.}(2025)]%
        {liu2025lamra}
\bibfield{author}{\bibinfo{person}{Yikun Liu}, \bibinfo{person}{Yajie Zhang},
  \bibinfo{person}{Jiayin Cai}, \bibinfo{person}{Xiaolong Jiang},
  \bibinfo{person}{Yao Hu}, \bibinfo{person}{Jiangchao Yao},
  \bibinfo{person}{Yanfeng Wang}, {and} \bibinfo{person}{Weidi Xie}.}
  \bibinfo{year}{2025}\natexlab{}.
\newblock \showarticletitle{{LamRA}: Large Multimodal Model as Your Advanced
  Retrieval Assistant}. In \bibinfo{booktitle}{\emph{IEEE/CVF Conference on
  Computer Vision and Pattern Recognition}}. \bibinfo{pages}{4015--4025}.
\newblock


\bibitem[Liu et~al\mbox{.}(2021)]%
        {liu2021cirr}
\bibfield{author}{\bibinfo{person}{Zheyuan Liu}, \bibinfo{person}{Cristian
  Rodriguez-Opazo}, \bibinfo{person}{Damien Teney}, {and}
  \bibinfo{person}{Stephen Gould}.} \bibinfo{year}{2021}\natexlab{}.
\newblock \showarticletitle{Image Retrieval on Real-life Images with
  Pre-trained Vision-and-Language Models}. In
  \bibinfo{booktitle}{\emph{IEEE/CVF International Conference on Computer
  Vision}}. \bibinfo{pages}{2125--2134}.
\newblock


\bibitem[Opitz et~al\mbox{.}(2020)]%
        {opitz2018bier}
\bibfield{author}{\bibinfo{person}{Michael Opitz}, \bibinfo{person}{Georg
  Waltner}, \bibinfo{person}{Horst Possegger}, {and} \bibinfo{person}{Horst
  Bischof}.} \bibinfo{year}{2020}\natexlab{}.
\newblock \showarticletitle{Deep Metric Learning with {BIER}: Boosting
  Independent Embeddings Robustly}.
\newblock \bibinfo{journal}{\emph{IEEE Transactions on Pattern Analysis and
  Machine Intelligence}} \bibinfo{volume}{42}, \bibinfo{number}{2}
  (\bibinfo{year}{2020}), \bibinfo{pages}{276--290}.
\newblock
\href{https://doi.org/10.1109/TPAMI.2018.2848925}{doi:\nolinkurl{10.1109/TPAMI.2018.2848925}}


\bibitem[Saito et~al\mbox{.}(2023)]%
        {saito2023pic2word}
\bibfield{author}{\bibinfo{person}{Kuniaki Saito}, \bibinfo{person}{Kihyuk
  Sohn}, \bibinfo{person}{Xiang Zhang}, \bibinfo{person}{Chun-Liang Li},
  \bibinfo{person}{Chen-Yu Lee}, \bibinfo{person}{Kate Saenko}, {and}
  \bibinfo{person}{Tomas Pfister}.} \bibinfo{year}{2023}\natexlab{}.
\newblock \showarticletitle{{Pic2Word}: Mapping Pictures to Words for Zero-shot
  Composed Image Retrieval}. In \bibinfo{booktitle}{\emph{IEEE/CVF Conference
  on Computer Vision and Pattern Recognition}}. \bibinfo{pages}{19305--19314}.
\newblock


\bibitem[Shi et~al\mbox{.}(2025)]%
        {shi2025mapnet}
\bibfield{author}{\bibinfo{person}{Jiangming Shi}, \bibinfo{person}{Xiangbo
  Yin}, \bibinfo{person}{Yeyun Chen}, \bibinfo{person}{Yachao Zhang},
  \bibinfo{person}{Zhizhong Zhang}, \bibinfo{person}{Yuan Xie}, {and}
  \bibinfo{person}{Yanyun Qu}.} \bibinfo{year}{2025}\natexlab{}.
\newblock \showarticletitle{Multi-Schema Proximity Network for Composed Image
  Retrieval}. In \bibinfo{booktitle}{\emph{IEEE/CVF International Conference on
  Computer Vision}}. \bibinfo{pages}{19999--20008}.
\newblock


\bibitem[Sun et~al\mbox{.}(2025a)]%
        {sun2025cotmr}
\bibfield{author}{\bibinfo{person}{Zelong Sun}, \bibinfo{person}{Dong Jing},
  {and} \bibinfo{person}{Zhiwu Lu}.} \bibinfo{year}{2025}\natexlab{a}.
\newblock \showarticletitle{{CoTMR}: Chain-of-Thought Multi-Scale Reasoning for
  Training-Free Zero-Shot Composed Image Retrieval}. In
  \bibinfo{booktitle}{\emph{IEEE/CVF International Conference on Computer
  Vision}}. \bibinfo{pages}{22675--22684}.
\newblock


\bibitem[Sun et~al\mbox{.}(2025b)]%
        {sun2025cirlvlm}
\bibfield{author}{\bibinfo{person}{Zelong Sun}, \bibinfo{person}{Dong Jing},
  \bibinfo{person}{Guoxing Yang}, \bibinfo{person}{Nanyi Fei}, {and}
  \bibinfo{person}{Zhiwu Lu}.} \bibinfo{year}{2025}\natexlab{b}.
\newblock \showarticletitle{Leveraging Large Vision-Language Model as User
  Intent-aware Encoder for Composed Image Retrieval}.
\newblock \bibinfo{journal}{\emph{Proceedings of the AAAI Conference on
  Artificial Intelligence}} \bibinfo{volume}{39}, \bibinfo{number}{7}
  (\bibinfo{year}{2025}), \bibinfo{pages}{7149--7157}.
\newblock
\href{https://doi.org/10.1609/aaai.v39i7.32768}{doi:\nolinkurl{10.1609/aaai.v39i7.32768}}


\bibitem[Tang et~al\mbox{.}(2025)]%
        {tang2025osrcir}
\bibfield{author}{\bibinfo{person}{Yuanmin Tang}, \bibinfo{person}{Jue Zhang},
  \bibinfo{person}{Xiaoting Qin}, \bibinfo{person}{Jing Yu},
  \bibinfo{person}{Gaopeng Gou}, \bibinfo{person}{Gang Xiong},
  \bibinfo{person}{Qingwei Lin}, \bibinfo{person}{Saravan Rajmohan},
  \bibinfo{person}{Dongmei Zhang}, {and} \bibinfo{person}{Qi Wu}.}
  \bibinfo{year}{2025}\natexlab{}.
\newblock \showarticletitle{Reason-before-Retrieve: One-Stage Reflective
  Chain-of-Thoughts for Training-Free Zero-Shot Composed Image Retrieval}. In
  \bibinfo{booktitle}{\emph{IEEE/CVF Conference on Computer Vision and Pattern
  Recognition}}. \bibinfo{pages}{14400--14410}.
\newblock


\bibitem[Tian et~al\mbox{.}(2025)]%
        {tian2025ccin}
\bibfield{author}{\bibinfo{person}{Likai Tian}, \bibinfo{person}{Jian Zhao},
  \bibinfo{person}{Zechao Hu}, \bibinfo{person}{Zhengwei Yang},
  \bibinfo{person}{Hao Li}, \bibinfo{person}{Lei Jin}, \bibinfo{person}{Zheng
  Wang}, {and} \bibinfo{person}{Xuelong Li}.} \bibinfo{year}{2025}\natexlab{}.
\newblock \showarticletitle{{CCIN}: Compositional Conflict Identification and
  Neutralization for Composed Image Retrieval}. In
  \bibinfo{booktitle}{\emph{IEEE/CVF Conference on Computer Vision and Pattern
  Recognition}}. \bibinfo{pages}{3974--3983}.
\newblock


\bibitem[Ventura et~al\mbox{.}(2024)]%
        {ventura2024covr}
\bibfield{author}{\bibinfo{person}{Lucas Ventura}, \bibinfo{person}{Antoine
  Yang}, \bibinfo{person}{Cordelia Schmid}, {and} \bibinfo{person}{G{\"u}l
  Varol}.} \bibinfo{year}{2024}\natexlab{}.
\newblock \showarticletitle{{CoVR-2}: Automatic Data Construction for Composed
  Video Retrieval}.
\newblock \bibinfo{journal}{\emph{IEEE Transactions on Pattern Analysis and
  Machine Intelligence}} \bibinfo{volume}{46}, \bibinfo{number}{12}
  (\bibinfo{year}{2024}), \bibinfo{pages}{11409--11421}.
\newblock
\href{https://doi.org/10.1109/tpami.2024.3463799}{doi:\nolinkurl{10.1109/tpami.2024.3463799}}


\bibitem[Wen et~al\mbox{.}(2024)]%
        {wen2024limn}
\bibfield{author}{\bibinfo{person}{Haokun Wen}, \bibinfo{person}{Xuemeng Song},
  \bibinfo{person}{Jianhua Yin}, \bibinfo{person}{Jianlong Wu},
  \bibinfo{person}{Weili Guan}, {and} \bibinfo{person}{Liqiang Nie}.}
  \bibinfo{year}{2024}\natexlab{}.
\newblock \showarticletitle{Self-Training Boosted Multi-Factor Matching Network
  for Composed Image Retrieval}.
\newblock \bibinfo{journal}{\emph{IEEE Transactions on Pattern Analysis and
  Machine Intelligence}} \bibinfo{volume}{46}, \bibinfo{number}{5}
  (\bibinfo{year}{2024}), \bibinfo{pages}{3665--3678}.
\newblock
\href{https://doi.org/10.1109/tpami.2023.3346434}{doi:\nolinkurl{10.1109/tpami.2023.3346434}}


\bibitem[Wen et~al\mbox{.}(2023)]%
        {wen2023tgcir}
\bibfield{author}{\bibinfo{person}{Haokun Wen}, \bibinfo{person}{Xian Zhang},
  \bibinfo{person}{Xuemeng Song}, \bibinfo{person}{Yinwei Wei}, {and}
  \bibinfo{person}{Liqiang Nie}.} \bibinfo{year}{2023}\natexlab{}.
\newblock \showarticletitle{Target-Guided Composed Image Retrieval}. In
  \bibinfo{booktitle}{\emph{Proceedings of the 31st ACM International
  Conference on Multimedia}}. \bibinfo{publisher}{ACM},
  \bibinfo{pages}{915--923}.
\newblock
\href{https://doi.org/10.1145/3581783.3611817}{doi:\nolinkurl{10.1145/3581783.3611817}}


\bibitem[Wu et~al\mbox{.}(2021)]%
        {wu2019fashioniq}
\bibfield{author}{\bibinfo{person}{Hui Wu}, \bibinfo{person}{Yupeng Gao},
  \bibinfo{person}{Xiaoxiao Guo}, \bibinfo{person}{Ziad Al-Halah},
  \bibinfo{person}{Steven Rennie}, \bibinfo{person}{Kristen Grauman}, {and}
  \bibinfo{person}{Rogerio Feris}.} \bibinfo{year}{2021}\natexlab{}.
\newblock \showarticletitle{{Fashion IQ}: A New Dataset Towards Retrieving
  Images by Natural Language Feedback}. In \bibinfo{booktitle}{\emph{IEEE/CVF
  Conference on Computer Vision and Pattern Recognition (CVPR)}}.
  \bibinfo{pages}{11307--11317}.
\newblock


\bibitem[Xing et~al\mbox{.}(2025a)]%
        {xing2025context}
\bibfield{author}{\bibinfo{person}{Eric Xing}, \bibinfo{person}{Pranavi
  Kolouju}, \bibinfo{person}{Robert Pless}, \bibinfo{person}{Abby Stylianou},
  {and} \bibinfo{person}{Nathan Jacobs}.} \bibinfo{year}{2025}\natexlab{a}.
\newblock \showarticletitle{{ConText-CIR}: Learning from Concepts in Text for
  Composed Image Retrieval}. In \bibinfo{booktitle}{\emph{IEEE/CVF Conference
  on Computer Vision and Pattern Recognition}}. \bibinfo{pages}{19638--19648}.
\newblock


\bibitem[Xing et~al\mbox{.}(2025b)]%
        {xing2025quari}
\bibfield{author}{\bibinfo{person}{Eric Xing}, \bibinfo{person}{Abby
  Stylianou}, \bibinfo{person}{Robert Pless}, {and} \bibinfo{person}{Nathan
  Jacobs}.} \bibinfo{year}{2025}\natexlab{b}.
\newblock \showarticletitle{{QuARI}: Query Adaptive Retrieval Improvement}. In
  \bibinfo{booktitle}{\emph{Advances in Neural Information Processing
  Systems}}, Vol.~\bibinfo{volume}{38, Main Conference}.
  \bibinfo{publisher}{Curran Associates, Inc.}, \bibinfo{pages}{62890--62911}.
\newblock
\href{https://doi.org/10.52202/085713-2108}{doi:\nolinkurl{10.52202/085713-2108}}


\bibitem[Yang et~al\mbox{.}(2026)]%
        {yang2026recall}
\bibfield{author}{\bibinfo{person}{Tianyu Yang}, \bibinfo{person}{ChenWei He},
  \bibinfo{person}{Xiangzhao Hao}, \bibinfo{person}{Tianyue Wang},
  \bibinfo{person}{Jiarui Guo}, \bibinfo{person}{Haiyun Guo},
  \bibinfo{person}{Leigang Qu}, \bibinfo{person}{Jinqiao Wang}, {and}
  \bibinfo{person}{Tat-Seng Chua}.} \bibinfo{year}{2026}\natexlab{}.
\newblock \showarticletitle{{ReCALL}: Recalibrating Capability Degradation for
  {MLLM}-based Composed Image Retrieval}. In \bibinfo{booktitle}{\emph{IEEE/CVF
  Conference on Computer Vision and Pattern Recognition}}.
  \bibinfo{pages}{38763--38773}.
\newblock


\bibitem[Yoon et~al\mbox{.}(2024)]%
        {yoon2024searchadaptor}
\bibfield{author}{\bibinfo{person}{Jinsung Yoon}, \bibinfo{person}{Yanfei
  Chen}, \bibinfo{person}{Sercan Arik}, {and} \bibinfo{person}{Tomas Pfister}.}
  \bibinfo{year}{2024}\natexlab{}.
\newblock \showarticletitle{Search-Adaptor: Embedding Customization for
  Information Retrieval}. In \bibinfo{booktitle}{\emph{Proceedings of ACL
  (Volume 1: Long Papers)}}. \bibinfo{pages}{12230--12247}.
\newblock
\href{https://doi.org/10.18653/v1/2024.acl-long.661}{doi:\nolinkurl{10.18653/v1/2024.acl-long.661}}


\bibitem[Zhang et~al\mbox{.}(2024)]%
        {zhang2024magiclens}
\bibfield{author}{\bibinfo{person}{Kai Zhang}, \bibinfo{person}{Yi Luan},
  \bibinfo{person}{Hexiang Hu}, \bibinfo{person}{Kenton Lee},
  \bibinfo{person}{Siyuan Qiao}, \bibinfo{person}{Wenhu Chen},
  \bibinfo{person}{Yu Su}, {and} \bibinfo{person}{Ming-Wei Chang}.}
  \bibinfo{year}{2024}\natexlab{}.
\newblock \showarticletitle{{MagicLens}: Self-Supervised Image Retrieval with
  Open-Ended Instructions}. In \bibinfo{booktitle}{\emph{Proceedings of the
  41st International Conference on Machine Learning}}
  \emph{(\bibinfo{series}{Proceedings of Machine Learning Research},
  Vol.~\bibinfo{volume}{235})}. \bibinfo{publisher}{PMLR},
  \bibinfo{pages}{59403--59420}.
\newblock


\bibitem[Zhou et~al\mbox{.}(2026)]%
        {zhou2026tgrcpq}
\bibfield{author}{\bibinfo{person}{Kun Zhou}, \bibinfo{person}{Fadratul~Hafinaz
  Hassan}, {and} \bibinfo{person}{Keng~Hoon Gan}.}
  \bibinfo{year}{2026}\natexlab{}.
\newblock \showarticletitle{Teacher-guided residual calibration for
  product-quantized cross-modal retrieval}.
\newblock \bibinfo{journal}{\emph{Knowledge-Based Systems}}
  \bibinfo{volume}{351} (\bibinfo{year}{2026}), \bibinfo{pages}{116763}.
\newblock
\href{https://doi.org/10.1016/j.knosys.2026.116763}{doi:\nolinkurl{10.1016/j.knosys.2026.116763}}


\end{thebibliography}
\end{document}